# Ambient-Dried Carbon Xerogels with Reduced Graphene Oxide for Thermoelectric Thermal Insulation

Shoeb ATHAR[1,2], Jérémy GUAZZAGALOPPA[1,2], and Philippe JUND[1,*]

1. ICGM, Univ Montpellier, CNRS, ENSCM, 34293 Montpellier, France
2. HUTCHINSON SA - Rue Gustave Nourry, 45120 Châlette-sur-Loing, France

[*] Corresponding author. E-mail address: philippe.jund@umontpellier.fr (Philippe JUND)

## Abstract

Thermal insulation sustains a temperature difference across its thickness. A thermoelectric (TE) insulator could convert part of the heat that crosses it into electricity, for example to power wireless sensors, but it must conduct electricity while keeping a low thermal conductivity, $\lambda$. Porous resorcinol–formaldehyde (RF) xerogels dried at ambient pressure are low-cost insulators that pyrolysis makes conducting, but their TE figure of merit, ZT, remains low. Conductive fillers raise ZT in RF-derived aerogels, but only in small freeze-dried samples with $\lambda$ = 60–95 mW $m^{-1}$ $K^{-1}$. Here, RF xerogels catalysed by acid with poly(diallyldimethylammonium chloride) were dried by evaporation as 15 × 15 cm plates, pyrolysed at 850 °C and 1050 °C, and doped during gelation with iron and copper acetates (low form factor) or reduced graphene oxide (rGO, high form factor). Pyrolysis at 1050 °C raised the electrical conductivity, $\sigma$, from $10^{-10}$ to 67 S $m^{-1}$, while the porosity remained above 85% and $\lambda$ at 32 mW $m^{-1}$ $K^{-1}$, about a third of that of freeze-dried carbon RF aerogels. The acetates precipitated or agglomerated before reaching percolation, whereas monolithic plates were obtained up to 95 wt% rGO. Both $\sigma$ and the Seebeck coefficient, $\alpha$, increased up to 60–70 wt% rGO, an effect attributed to energy filtering at the rGO/carbon interfaces, and then decreased as the sheets aggregated. With 60 wt% rGO, the xerogel pyrolysed at 1050 °C reached $\sigma$ = 175 S $m^{-1}$, $\alpha$ = 44 µV $K^{-1}$ and ZT(300 K) = $2.4 \times 10^{-3}$, about a quarter of the best values of the freeze-dried hybrids, but with $\lambda$ = 43 mW $m^{-1}$ $K^{-1}$, about 30–55% lower than theirs. The cost of rGO at such contents, however, calls for cheaper fillers that reproduce this effect at lower contents.

**Keywords:** resorcinol–formaldehyde; carbon xerogel; reduced graphene oxide; thermoelectric; thermal superinsulation; energy filtering

## 1. Introduction

Every layer of thermal insulation sustains a temperature difference across its thickness, and the heat that still crosses it is normally lost. If the insulating material were itself thermoelectric, part of this heat could be converted into electricity on the spot, without a separate generator, for example to supply low-power sensors embedded where wiring is impractical. This requires an insulator that conducts electricity without losing its thermal insulating performance. Resorcinol–formaldehyde (RF) gels are a good starting point: Pekala’s aqueous polycondensation of resorcinol and formaldehyde [1] yields gels whose aerogels conduct heat less than still air at room temperature [2], and pyrolysis converts them into electrically conducting carbon gels [3]. Their porosity is normally preserved only by supercritical drying, because capillary stresses during evaporation make the gel shrink or crack and can leave a dense solid [3]. Adjusting the pH of the starting solution [4] or adding a cationic polyelectrolyte that stabilizes the RF nanostructure electrostatically during drying [5] avoids this, giving porous xerogels by simple evaporation at ambient pressure. This process is far cheaper than supercritical drying and is not limited by the size of an autoclave, so large plates can be molded.

The efficiency of thermoelectric (TE) conversion increases with $ZT = \alpha^2\sigma T/\lambda$, the dimensionless figure of merit, in which $\alpha$, $\sigma$ and $\lambda$ are the Seebeck coefficient and the electrical and thermal conductivities, and $T$ is the absolute temperature [6]. In conventional TE materials, these coefficients are linked through the charge-carrier concentration, and the difficulty is to raise the power factor, $\alpha^2\sigma$, without raising $\lambda$ [6]. Thermal superinsulators pose the opposite problem: their $\lambda$ is roughly two orders of magnitude below that of commercial $Bi_2Te_3$-based thermoelectric alloys, but their $\sigma$ is negligible. Making them conduct without destroying their porosity can therefore raise $ZT$ by many orders of magnitude, even if the values remain far below those of dense semiconductors. Our group has studied this approach for a silica-based superinsulator, combining transport measurements with *ab initio* calculations [7]. For insulation, moreover, what matters is the electrical power recovered per unit area at unchanged insulating performance, and a low power density can be offset by the large areas that insulation covers [8].

The carbon xerogels (carbogels) we developed in a previous study [8] were made by this ambient-drying route. Pyrolysis at 850 °C raised their electrical conductivity by about eleven orders of magnitude, and oxidized polyacrylonitrile (PANOX) fibres raised it further, giving $ZT(300\ \mathrm{K}) = 8 \times 10^{-4}$ at 10 wt% PANOX with $\lambda = 37\ \mathrm{mW\ m^{-1}\ K^{-1}}$. Sealed under vacuum as a thermoelectric vacuum insulation panel, a single p-type element of this material acted as the sensing element of a WiFi-connected vacuum-failure detector, its voltage collapsing when the vacuum was lost [8]. The same study defined a target for large-area energy harvesting: a p-type material with $\alpha \approx 50$ µV $K^{-1}$, $\sigma \approx 10^3$ S $m^{-1}$ and $\lambda \approx 30$ mW $m^{-1}$ $K^{-1}$ would raise the calculated power density of a 1 $m^2$ module from 0.125 to 5.5 W $m^{-2}$ for a 100 °C temperature difference [8]. The fibers fell short of this target in both $\sigma$ (159 S $m^{-1}$) and $\alpha$ (about 25 µV $K^{-1}$), and contents above about 10 wt% lowered $\alpha$ [8]. Other conductive fillers were therefore needed, and to help screen them we built, in a companion study, an all-atom model of the RF skeleton, with iron as the first dopant [9].

Conducting aerogels built from carbon nanotubes, graphene or PEDOT:PSS, some decorated with silver, reach higher ZT than our carbogels, and in several of them α and σ rise together with the filler content [10–14]. In the RF-derived ones, this was attributed to energy filtering by potential barriers at the interfaces between the filler and the pyrolysed carbon [10, 12, 14], as in our fibre-doped carbogels [8]. These hybrids, however, are ill-suited to insulating large surfaces. They were freeze-dried as small monoliths, a route that is difficult to scale up; their 40–60 wt% of fillers would make square meters of material costly; in addition they conduct heat at 60–95 mW $m^{-1}$ $K^{-1}$ [10, 12, 14], well above the 37 mW $m^{-1}$ $K^{-1}$ of our fibre-doped carbogels [8]. A filler for large-area RF insulation must instead reach electrical percolation at a content low enough to preserve $\lambda$, a content that falls as the form factor of the filler (the ratio of its largest to its smallest dimension) rises [8]; it must withstand acid-catalyzed gelation and evaporative drying without disrupting the gel; and it must be cheap. Metal salts and reduced graphene oxide (rGO) lie at the two extremes of form factor. Iron and copper acetates are inexpensive and dissolve in the aqueous sol, so the metal can in principle be distributed at the molecular scale; iron is also the dopant examined in the companion model [9]. rGO sheets have a very high form factor and conductivity and a large interface with the carbon matrix, where barrier effects of the kind invoked in ref. [8, 14] could act, but they are costlier and harder to disperse.

Here, we compare the two filler families in RF xerogels dried by evaporation at ambient pressure and pyrolysed at 850 °C and 1050 °C. The fillers are added to the sol before gelation: copper and iron acetates, the latter at 1–6 wt%, and rGO at up to 95 wt%. Unlike the hybrid aerogels of refs. [10, 12, 14], these xerogels are dried by simple evaporation, without solvent exchange or freeze-drying, directly as 15 × 15 × 1 cm plates whose thermal conductivity, measured with a heat-flow meter, remains below 50 mW $m^{-1}$ $K^{-1}$. We first relate the composition and porous texture of the undoped xerogels to the pyrolysis temperature, by elemental analysis, mercury porosimetry, nitrogen physisorption and scanning electron microscopy (SEM), and measure their TE properties. We then follow the dispersion of each filler and its effect on $\sigma$, $\alpha$ and $\lambda$, which shows why the metal salts fail before percolation and identifies an optimal rGO content. The materials are compared with the fibre-doped carbogels of ref. [8] and the TE aerogels of refs. [10–14]; the pyrolysis program, the fillers and the measurement methods are described in the Supplementary Information (SI).

## 2. Experimental Methods

### 2.1 Synthesis of the RF xerogels

RF xerogels were synthesized by polycondensation of resorcinol (R; Fisher, 98%) with formaldehyde (F; Aldrich, 37 wt% in water, stabilized with 10–15% methanol) in water under acid catalysis, following the protocol described in ref. [8]. 20.38 g of R were dissolved in 200 mL of water, and 5.0 g of poly(diallyldimethylammonium chloride) (pDADMAC, P) were added. After magnetic stirring, the pH, generally close to 6, was adjusted to 2 by slow addition of a 10 M HCl catalyst solution (C), and 30.02 g of F were added. The solution was mixed by magnetic stirring, poured into a hermetically closed mold and kept in an oven at 90 °C for 24 h; the mold was then opened and the aqueous gel was dried by evaporation in air in an oven at 90 °C for a further 24 h, giving an RF xerogel plate 1 cm thick and 15 cm wide. Plates of the desired dimensions and shapes can thus be produced at large scale, provided that the synthesis parameters (Table 1) are respected.

The main synthesis variables are the R/F molar ratio, the initial pH of the gelation solution and the quantities of HCl catalyst and of water. The R/F molar ratio, which determines the degree of cross-linking of the polymer, was fixed at 0.5, a ratio considered stoichiometric in the literature [1, 15]. The quantity of water acts on the specific surface area and on the density, a high dilution leading to a low-density material with a low specific surface area [16]. The quantity of catalyst determines the reaction kinetics: the more the catalyst is in excess, the faster the reaction and the more nanostructured the material, owing to smaller particles, but the denser it is, and the larger its shrinkage after drying [15, 17]. Unlike the usual practice, pDADMAC was added before gelation to improve the affinity between the polymer network and water. This cationic polymer acts as a structuring agent and as a surfactant by electrostatic stabilization of the RF nanoparticles, which limits the shrinkage and the cracking usually caused by evaporative drying [5, 18]. In small quantities, it gives small clusters and increases the specific surface area; in large quantities, the electrostatic interactions between its cationic groups and the anionic intermediates of the RF reaction favour large RF clusters, and thus macropores, and an excessive quantity isolates the clusters and finally leads to a powder.

**Table 1.** Synthesis parameters and mass and molar ratios between the components of the formulation.

| Component | Mass (g) | Ratio | Value |
| --- | --- | --- | --- |
| Water | 200 | R/water (mass) | 0.1 |
| Resorcinol (R) | 20.38 | R/P (mass) | 4.08 |
| pDADMAC (P) | 5.0 | | |
| Formaldehyde (F) | 30.02 | R/F (molar) | 0.5 |
| HCl 10 M (C) | to pH = 2 | | |

## 2.2 Pyrolysis

Pyrolysis yields a carbon material by an almost total elimination of heteroatoms such as N, O, H or S. It is carried out between 600 °C and 1200 °C under a flow of inert gas to prevent the combustion of the xerogel, and the resulting carbon xerogel consists of more or less ordered graphitic crystallites (polyaromatic carbons) [3]. After drying, the gels were pyrolysed in a pyrolysis furnace under a constant nitrogen flow of 25 mL $min^{-1}$, with a heating ramp of 1 °C $min^{-1}$ to preserve the xerogel structure as much as possible. The program includes a 1 h dwell at 140 °C, to ensure that all the water molecules adsorbed at the surface are evaporated, and a 30 min dwell at the final temperature before cooling to room temperature under nitrogen (SI Fig. S1); beyond 600 °C, the $CH_2$ bonds and the –$CH_2$–O–$CH_2$– bridges are eliminated [19]. Final temperatures of 850 °C and 1050 °C were used for the structural and TE study, and the elemental analysis also includes a xerogel pyrolysed at 650 °C [8]; the maximum temperature was limited to 1050 °C for the reasons discussed in Section 3.1.

## 2.3 Insertion of the conductive fillers

The conductive fillers can be inserted either after pyrolysis, by impregnation, or directly during mixing or gelation. Impregnation requires several operator interventions (preparation of the doping solutions, impregnation, drying and reduction), and the quantity of dopant deposited is very difficult to control precisely. The fillers were therefore inserted during gelation, which ensures their presence and their quantity by mass balance. Two types of fillers were used, distinguished by their form factor, the ratio of the maximum to the minimum Féret diameter [20], which determines the quantity of filler needed to reach a percolation threshold and thus create a conduction path through the whole volume of the material: metal salts of low form factor, iron acetate (AcFe) and copper acetate (AcCu), and rGO of high form factor, all purchased from Sigma-Aldrich (SI Table S1).

The iron and copper acetates dissolve well in water and were incorporated directly into the water needed for gelation. Since formaldehyde is a strong reducing agent, care must be taken not to form a precipitate, which would lead to an inhomogeneous gel containing metal agglomerates; ultrasonic mixing, combined with the acid catalysis (pH = 2), gives a homogeneous dispersion by slow addition of the fillers. Complexing agents such as EDTA (ethylenediaminetetraacetic acid) or HEDTA (hydroxyethylethylenediaminetriacetic acid) were avoided, as they could alter or inhibit the structuring role of pDADMAC. rGO, which is more difficult to disperse homogeneously because of its high form factor, was first dispersed in water by ultrasonication until a homogeneous dispersion was obtained; this dispersion was then added to the gelation solution, its water being deducted from the water to be added to the gelation solution. Ultrasonication was performed with a UP200St device (Hielscher; 200 W generator, 7 mm sonotrode), whose cavitation breaks agglomerates into aggregates and then into individually dispersed particles, the collisions between particles breaking the van der Waals interactions that hold them together [21] (SI Section S1.3). The protocol of Section 2.1 was otherwise followed, the pH being kept at 2 after the addition of the fillers.

The filler content, expressed as a mass percentage of the reactive solids (resorcinol, formaldehyde and pDADMAC corrected for their purities, 32.8 g per batch; 60 wt% rGO thus corresponds to about 20 g of rGO), adds a synthesis variable, and several contents were tested for each filler in order to reach the percolation threshold. The tests were organized with a design of experiments (Statistica software [22]), in which output parameters such as the shrinkage, the mechanical aspect and the homogeneity of the plate colour (reflecting the quality of the filler dispersion) were rated from 1 to 5. Iron acetate was varied from 1 to 6 wt% and rGO from 0 to 95 wt%, over about fifteen syntheses.

## 2.4 Characterization

The thermal conductivity $\lambda$ was measured at room temperature through the thickness of the plates with an HFM 436 heat-flow meter (NETZSCH), a steady-state transverse-gradient fluxmeter compliant with ISO 8301 [23], suited to flat square samples and to the low thermal conductivities of these materials (always below 50 mW $m^{-1}$ $K^{-1}$), with a measurement range of 2 mW $m^{-1}$ $K^{-1}$ to 2 W $m^{-1}$ $K^{-1}$ and an error of ±0.3 mW $m^{-1}$ $K^{-1}$. The electrical conductivity $\sigma$ was measured at room temperature by electrochemical impedance spectroscopy (EIS) with an MTZ-35 impedance analyzer (BioLogic) driven by the MT-Lab software. The sample was placed between two copper electrodes covering its two large faces, so that $\sigma$ was measured through the thickness of the plate, with graphene sheets on both faces to ensure a good electrical contact, and a sinusoidal voltage of 100 mV was applied over a frequency range of $10^{-1}$ to $10^{7}$ Hz. After checking that the system was linear (Ohm’s law, which validates the contacts) and stationary, the spectra were described by a parallel RC equivalent circuit, whose Nyquist representation is a semicircle of radius $R/2$, and $\sigma$ was obtained from the resistance $R$ and the thickness $l$ and surface area $S$ of the sample as $\sigma = l/(RS)$. The Seebeck coefficient $\alpha$ was measured under helium with a ZEM-3 system (Ulvac-Riko). The samples were prismatic or cylindrical bars cut through the thickness of the plates, within the dimensions accepted by the instrument (2–4 mm thick or in diameter, 5–22 mm high), with flat end faces for ohmic contact with the electrodes. A temperature difference was applied along the bar axis, and $\alpha = -\Delta V/\Delta T$ was obtained from the voltage and temperature difference measured by two thermocouples on the side face of the bar. $ZT(300\ \mathrm{K}) = \alpha^2\sigma T/\lambda$ was calculated from $\lambda$ (HFM), $\sigma$ (EIS) and $\alpha$ (ZEM-3), all measured through the thickness of the plates. The density $\rho$ given with the TE properties (Tables 4–6) was obtained by weighing the dried samples on a precision electronic balance.

SEM was performed with a Gemini 300 microscope (ZEISS) at accelerating voltages of 5 and 10 kV, after an Au/Pd coating to improve the contrast, coupled with an XFlash 5030 energy-dispersive X-ray (EDX) detector (Bruker) for elemental analysis. The porous texture was characterized by mercury porosimetry with an AutoPore IV porosimeter (Micromeritics; pore diameters from 3 nm to 1 mm), the pore diameter $D$ being obtained from the intrusion pressure $P$ by the Washburn equation, $D = -4\gamma \cos \theta/P$, assuming cylindrical pores with $\gamma = 0.485\ \mathrm{N\ m^{-1}}$ the surface tension of mercury and $\theta = 130°$ its contact angle [24]. Nitrogen adsorption–desorption isotherms were recorded at 77 K with a TriStar 3000 analyzer (Micromeritics), and the specific surface area $S_{\mathrm{BET}}$ (SI, Eq. S24), determined more accurately by this method than by mercury porosimetry, was calculated by the Brunauer–Emmett–Teller (BET) method in the relative pressure range $0.05 < P/P_0 < 0.35$, with a cross-sectional area of 0.162 $\mathrm{nm}^2$ for the nitrogen molecule [25, 26]. For both methods, pieces of 2 cm × 2 cm × 1 cm were degassed under vacuum at 25 °C for 16 h, the mass loss during this pretreatment being recorded and the mass of the dried sample being used in the calculations, and the measurements were carried out on three independent samples. The C, H, O and S contents were determined with a FlashSmart Elemental Analyzer 1112 (Thermo Fisher Scientific), by flash combustion for C, H and S and by pyrolysis for O. The principles of these characterization techniques and the corresponding equations are given in SI Section S2.

# 3. Results and Discussion

## 3.1 Influence of pyrolysis on the composition and porous texture

Pyrolysis is generally accompanied by mass losses due to the fusion of the network. The resulting structural changes can lead to a volume shrinkage of the material, and thus to a strong increase in its density, accompanied by an increase in the specific surface area at low pyrolysis temperatures and then a decrease at higher temperatures [27]. This does not occur for RF xerogels, which are thermally stable enough not to undergo fusion of their polymer network during pyrolysis [28]. A densification of the order of 10–20% is nevertheless observed, with a decrease in the pore volume, the appearance of a microporous network and an increase in the specific surface area [29, 30]. This generally holds up to a pyrolysis temperature of about 1200 °C. At higher temperatures, the carbon chains reorganize and the open porosity closes, so that the microporous volume and the specific surface area decrease [31, 32]; this is partly why the maximum pyrolysis temperature was set at 1050 °C in this work.

The influence of pyrolysis on xerogels formulated according to our protocol was first studied by elemental analysis (Table 2). The elemental analyses of the non-pyrolysed xerogel and of the xerogels pyrolysed at 650 °C and 850 °C (Table 2), and the porous texture and SEM images of the non-pyrolysed and 850 °C xerogels (Table 3, Figs. 1 and 2), were reported in the SI of ref. [8]; they are recalled here for comparison with the new data at 1050 °C. Pyrolysis raises the carbon content from 61 wt% for the non-pyrolysed xerogel to 83, 87 and 90 wt% at 650, 850 and 1050 °C, while the H and O contents fall. The pyrolysis therefore remains incomplete at 650 °C, and the small change between 850 °C and 1050 °C shows that it is almost complete at 1050 °C.

**Table 2.** Elemental analysis of the non-pyrolysed RF xerogel and of RF xerogels pyrolysed at three temperatures. The first three rows were reported in the SI of ref. [8].

| Sample | C (wt%) | H (wt%) | O (wt%) | S (wt%) |
|---|---|---|---|---|
| RF xerogel | 61.23 | 6.13 | 31.2 | < 1 |
| RF P650 | 82.61 | 2.91 | 12.41 | < 1 |
| RF P850 | 87.12 | 0.79 | 8.34 | < 1 |
| RF P1050 | 89.92 | 0.64 | 5.84 | < 1 |

After drying, the gels are monolithic. Whereas the shrinkage can be large for samples synthesized at high pH, none is observed after drying at pH = 2. A slight shrinkage, accompanied by an increase in density, appears after pyrolysis, showing that the porosity of the material is modified; this was studied by mercury porosimetry and nitrogen adsorption–desorption (Table 3, Fig. 1). In mercury porosimetry, since the sample is a parallelepiped of relatively large volume, a first intrusion step is observed at about 0.1 MPa, corresponding to the filling of the voids between particles, then a second step at about 0.6 MPa, corresponding to the filling of the smaller intra-particle voids, followed by a plateau from about 1 MPa, which suggests that all the porosity accessible to mercury has been taken into account. Table 3 shows a good repeatability between the three samples, with a low relative deviation, demonstrating their homogeneity; the same is seen in the pore size distributions (Fig. 1). The distribution of the non-pyrolysed xerogel shows a first peak at about 7 µm, corresponding to the first mercury intrusion, and a second peak at about 1.6 µm, corresponding to the second intrusion: the porosity probed by mercury lies in two types of pores between 1 µm and 20 µm. For the xerogels pyrolysed at 850 °C and 1050 °C, by contrast, a single peak is observed, at a pore size of about 3 µm.

**Table 3.** Structural properties of the non-pyrolysed RF xerogel and of the RF xerogels pyrolysed at 850 °C and 1050 °C (three samples each), from mercury porosimetry and nitrogen adsorption–desorption. The mass loss is that of the degassing pretreatment. The RF xerogel and RF P850 values were reported in the SI of ref. [8].

| Sample | Mass loss (%) | Pore volume ($cm^3\ g^{-1}$) | Porosity (%) | Skeletal density ($g\ cm^{-3}$) | Bulk density ($g\ cm^{-3}$) | $S_{BET}$ ($m^2\ g^{-1}$) |
| --- | --- | --- | --- | --- | --- | --- |
| RF xerogel (1) | 6.2 | 13.91 | 96 | 1.58 | 0.06 | 11.6 |
| RF xerogel (2) | 7.3 | 14.04 | 97 | 1.36 | 0.04 | 13.6 |
| RF xerogel (3) | 5.6 | 13.60 | 96 | 1.21 | 0.05 | 12.7 |
| RF P850 (1) | 3.3 | 7.92 | 92 | 1.38 | 0.11 | 601 |
| RF P850 (2) | 2.1 | 7.96 | 92 | 1.40 | 0.11 | 632 |
| RF P850 (3) | 2.7 | 8.26 | 92 | 1.36 | 0.11 | 630 |
| RF P1050 (1) | 1.9 | 6.99 | 88 | 1.31 | 0.12 | 825 |
| RF P1050 (2) | 2.3 | 6.88 | 86 | 1.28 | 0.14 | 818 |
| RF P1050 (3) | 2.2 | 7.28 | 88 | 1.29 | 0.13 | 821 |

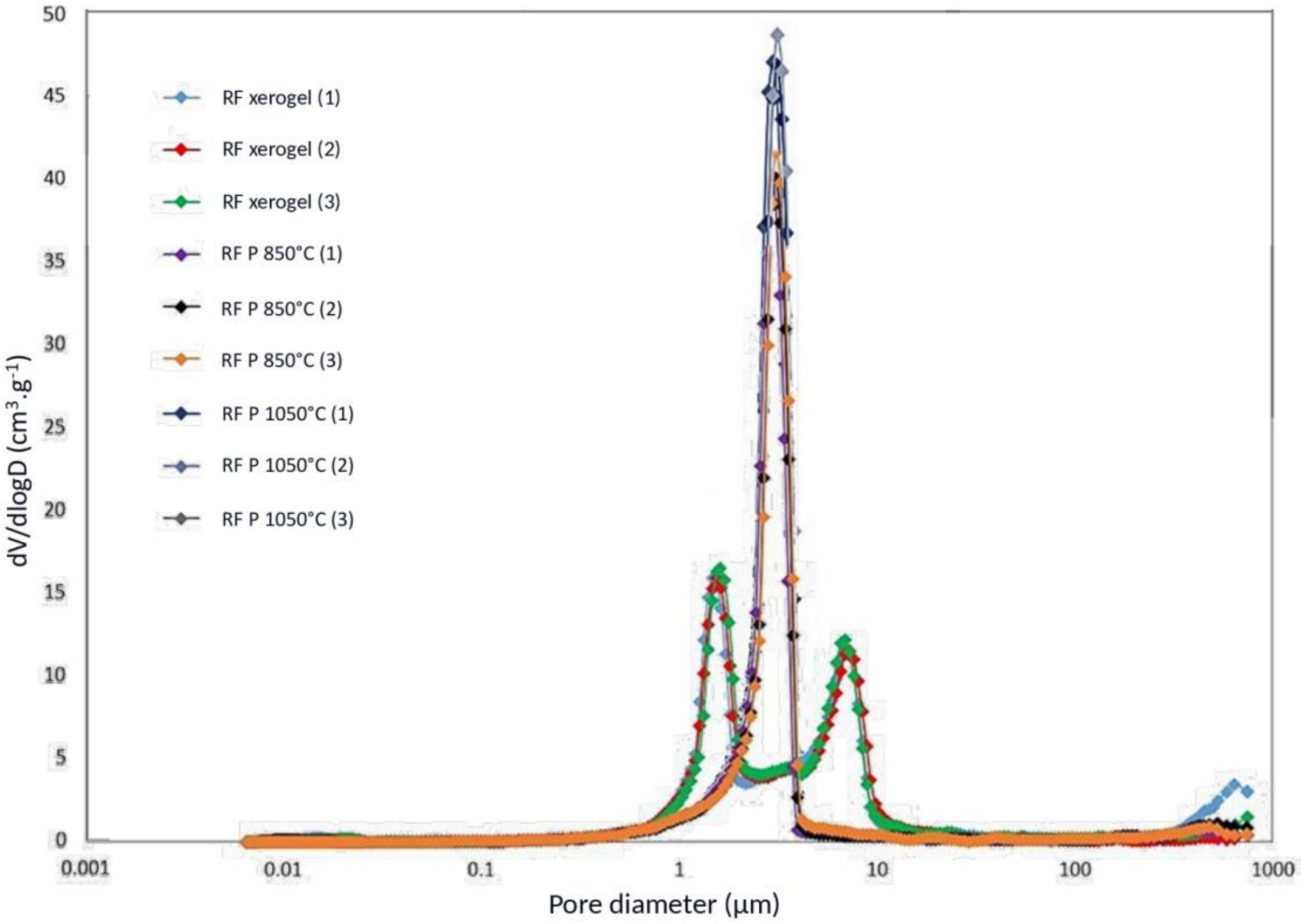

**Figure 1.** Pore size distributions of the non-pyrolysed RF xerogel and of the RF xerogels pyrolysed at 850 °C and 1050 °C (three samples each), from mercury porosimetry. RF xerogel and RF P850 data adapted from ref. [8], licensed under CC BY 4.0

The structures of these materials were also compared by SEM (Fig. 2). These results agree with the effect of pyrolysis on RF xerogels reported in the literature [29, 30]. Pyrolysis decreases the total pore volume (about 14 $cm^3$ $g^{-1}$ for the RF xerogel versus about 7 $cm^3$ $g^{-1}$ for RF P1050). It increases the specific surface area measured by nitrogen adsorption, $S_{BET}$ (about 12 $m^2$ $g^{-1}$ versus about 820 $m^2$ $g^{-1}$). Since mercury porosimetry does not probe pores smaller than 3 nm, the strong increase in $S_{BET}$ points to the microporosity that develops during the pyrolysis of RF gels [29], while the macroporosity probed by mercury becomes monomodal. Likewise, the SEM images clearly show that the pore volume decreases as the pyrolysis temperature increases. The two families of pores initially present (Fig. 2, A1–A3) give way to a single family after pyrolysis (Fig. 2, B1–B3 and C1–C3), in agreement with the pore size distributions (Fig. 1). These changes are very pronounced between the non-pyrolysed material and the material pyrolysed at 850 °C, and then tend to stabilize at 1050 °C, indicating that the pyrolysis is almost complete, in agreement with the elemental analysis (Table 2). The carbon xerogel thus has a densified and more structured network, which allows its use for thermal insulation at higher temperatures than its non-pyrolysed version.

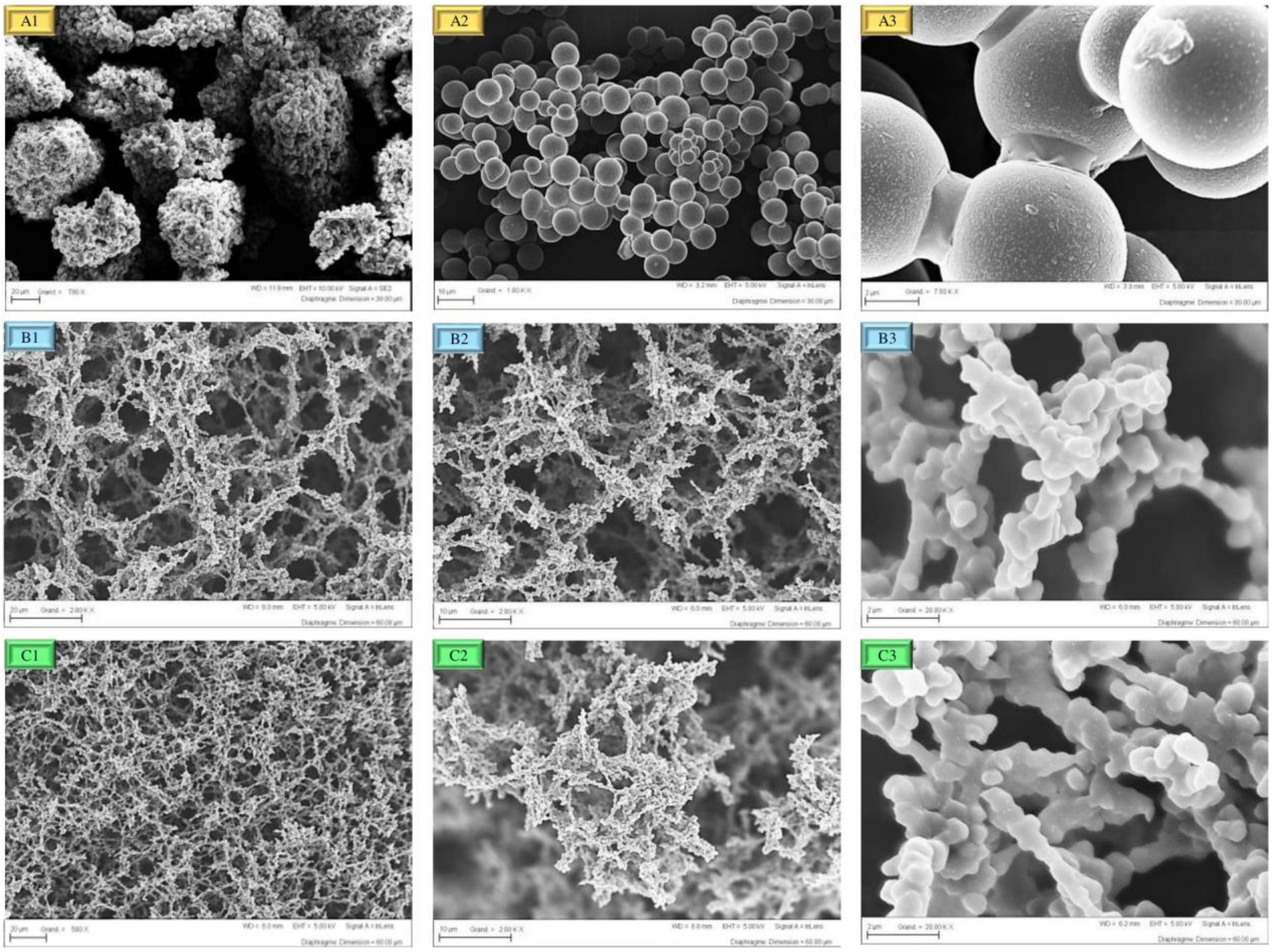

**Figure 2.** SEM images at scales of 20 µm, 10 µm and 2 µm (from left to right) of the non-pyrolysed RF xerogel (A1–A3) and of the RF xerogels pyrolysed at 850 °C (B1–B3) and 1050 °C (C1–C3). Images A1–A3 and B1–B3 adapted from ref. [8], licensed under CC BY 4.0

## 3.2 Thermoelectric properties of the undoped carbon xerogels

Pyrolysis improves the electronic properties of RF xerogels. Their electrical conductivity, exceptionally high for a carbon gel, results from a monolithic structure of carbon particles linked by covalent bonds, and therefore depends directly on the connection between particles. It increases further with the treatment temperature, owing to the appearance of new graphene layers and to lower contact resistances between particles. As discussed in ref. [8], conduction then combines the motion of charge carriers along the network through inter-aggregate contacts with their transfer between conducting segments separated by amorphous zones, by electron hopping or by tunnelling through potential barriers, both favored by thermal activation [33–35]. These mechanisms ensure a continuous diffusion of the charge carriers even where $\pi$ bonds are broken along the network chains, which preserves the percolation of the system.

The TE properties of the non-pyrolysed xerogel, taken as a reference, and of the xerogels pyrolysed at 850 °C and 1050 °C are given in Table 4. The non-pyrolysed material is an electrical insulator with the lowest figure of merit, $ZT(300\ \mathrm{K}) \approx 10^{-16}$. Pyrolysis at 850 °C makes it semiconducting: its electrical conductivity increases by about 11 orders of magnitude, to 10 $\mathrm{S\ m^{-1}}$, and $ZT(300\ \mathrm{K})$ reaches about $10^{-5}$ [8]. Increasing the pyrolysis temperature to 1050 °C raises the electrical conductivity further, to 67 $\mathrm{S\ m^{-1}}$, which improves $ZT(300\ \mathrm{K})$ by one more order of magnitude, to $1.4 \times 10^{-4}$.

Pyrolysis only slightly degrades the thermal insulation properties of the material. The thermal conductivity remains very low, $\lambda \leq 32\ \mathrm{mW\ m^{-1}\ K^{-1}}$, thanks to the high porosity, and the density, which increases slightly, also remains low, $\rho \leq 87\ \mathrm{kg\ m^{-3}}$. By comparison, the freeze-dried carbon RF aerogels used as matrices for the TE hybrids of refs. [10, 14] had $\lambda = 90\ \mathrm{mW\ m^{-1}\ K^{-1}}$, $\rho \approx 300\ \mathrm{kg\ m^{-3}}$, $\sigma = 119\ \mathrm{S\ m^{-1}}$ and $\alpha = 14\ \mathrm{\mu V\ K^{-1}}$: an electrical conductivity about twice ours, but a thermal conductivity about three times higher. Although semiconducting materials were obtained, $ZT(300\ \mathrm{K})$ remains low, about $10^{-4}$, partly because of the low Seebeck coefficients measured with the ZEM-3, $\alpha \leq 17\ \mathrm{\mu V\ K^{-1}}$. The TE properties therefore had to be improved further by inserting conductive fillers, with the aim of identifying a type of filler that optimizes them while preserving the thermal insulation and the low density of the material.

**Table 4.** Thermoelectric properties of the non-pyrolysed RF xerogel and of the RF xerogels pyrolysed at 850 °C and 1050 °C. The values of the first two materials were also reported in ref. [8].

| Sample | $\lambda$ ($\mathrm{mW\ m^{-1}\ K^{-1}}$) | $\sigma$ ($\mathrm{S\ m^{-1}}$) | $\alpha$ ($\mathrm{\mu V\ K^{-1}}$) | $ZT$ (300 K) | $\rho$ ($\mathrm{kg\ m^{-3}}$) |
| --- | --- | --- | --- | --- | --- |
| RF xerogel | 25 | $10^{-10}$ | 15 | $2.7 \times 10^{-16}$ | 70 |
| RF P850 | 30 | 10 | 17 | $2.9 \times 10^{-5}$ | 85 |
| RF P1050 | 32 | 67 | 15 | $1.4 \times 10^{-4}$ | 87 |

### 3.3 Doping with metal salts

Fillers of low form factor, for which $D_{\mathrm{min}} \approx D_{\mathrm{max}}$, can be assimilated to spheres. They include carbon blacks, whose electrical conductivity, generally between $10^{-4}$ and 10 $\mathrm{S\ m^{-1}}$, depends strongly on their specific surface area, structure and chemical composition [36], and which have been classified by the International Agency for Research on Cancer in group 2B, possibly carcinogenic to humans [37]; and metal powders, which generally require high concentrations to form a percolating, electrically conducting network, but whose conductivity, $\sigma \approx 10^{7}\ \mathrm{S\ m^{-1}}$, is much higher. Metal salts have been dispersed during the gelation of carbon gels to improve their electrical properties, with species such as Ag, Cu, Ni, Al, Fe, Ce, Mo, Cr, Zr, Ru, Co, Pd, Pt or W [38–42]. In TE aerogels, by contrast, silver was added as metallic flakes, at 17–55 wt% together with carbon nanotubes [12], whereas dissolved salts can in principle be dispersed at the molecular scale. Metal powders consist of aggregates of particles bound by strong bonds, which form agglomerates held by weak bonds, so that ultrasonic mixing is often required to disperse them. Moreover, owing to their acid–base properties, their addition during gelation modifies the pH of the solution; this strongly affects the reaction kinetics, and therefore the final structure and properties of the material, so that the pH must be readjusted after their addition.

Doping the RF xerogel with copper and iron acetates raised the first synthesis difficulties. Increasing the doping level causes a drastic decrease of the pH during gelation, which continues until drying, leading to the formation of a precipitate and to a total loss of the mechanical strength of the material. To circumvent this problem, the synthesis parameters were varied through the design of experiments, gradually increasing the filler content. With copper acetate, the pH quickly becomes very acid (pH $\approx$ 1), even for a content of about 1 wt%. It was readjusted by slow addition of NaOH, but the synthesis systematically gave a blue gelatinous precipitate of copper hydroxide, $Cu(OH)_2$, and no Cu-doped RF xerogel plate with a good mechanical strength could be obtained. This results from the strongly reducing effect of formaldehyde, which tends to reduce copper to its metallic form, combined with the presence of $OH^-$ groups in solution, which favors the formation of copper hydroxide. With iron acetate, the trend is globally the same, except that the pH drop is smaller, and the pH could be stabilized by adding water, without adding a base such as NaOH. Since the quantity of water strongly affects the structural properties and the density of the material (Section 2.1), this parameter can only be adjusted within certain limits. Contents high enough to reach the percolation threshold could therefore not be attained: above 3 wt%, a red–brown precipitate appeared, leading to the loss of the mechanical properties of the material. Fig. 3 shows the Fe-doped xerogels after each synthesis step (gelation, drying and pyrolysis at 850 °C) for contents from 1 to 6 wt%. Despite the additional water (R/water decreased from 0.1 to 0.06), all the xerogels containing more than 3 wt% of filler are cracked, the cracks being more pronounced at 5 and 6 wt%. The materials that retained some mechanical strength were pyrolysed at 850 °C, a temperature that was not exceeded in order to preserve their structure as much as possible, and their electrical properties were then characterized by EIS (Fig. 4).

Fig. 4a shows the Nyquist diagrams of the undoped and Fe-doped xerogels. The electrical conductivity was calculated from these diagrams and from the thickness and surface area of each sample (Section 2.4); since the samples had different dimensions, the resistances in Fig.

4a are not directly comparable, whereas $\sigma$ increases slightly with the doping level up to 3 wt% Fe, the highest content that could be measured (Table 5). However, depending on the area studied, the Nyquist diagram of the 3 wt% Fe xerogel gives two different resistance values (Fig. 4b), suggesting that the dispersion of the fillers is not homogeneous. The thermal conductivity, the Seebeck coefficient and the density were also measured (Table 5). The doping levels used here affect the thermal conductivity of the material only very slightly, and the density increases slightly with the filler content. The Seebeck coefficient remains very low. Although the electrical conductivity increases with the doping level, it remains too low, and not homogeneous enough over the whole material, to ensure that the percolation threshold has been reached; $ZT$(300 K) therefore remains of the same order of magnitude, about $10^{-5}$.

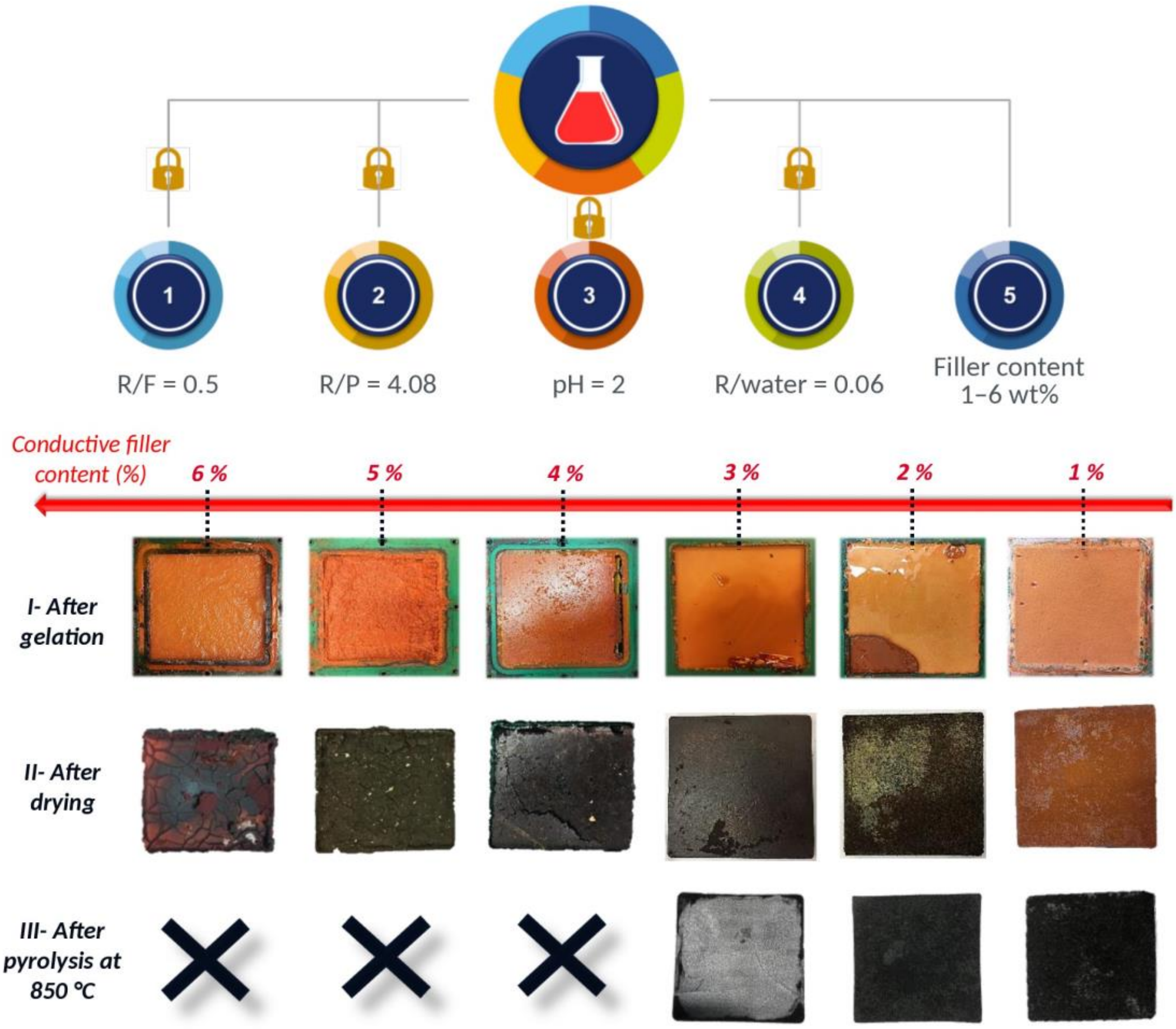

**Figure 3.** Synthesis parameters and photographs of the Fe-doped xerogels after each synthesis step (gelation, drying and pyrolysis at 850 °C), for filler contents from 1 to 6 wt%.

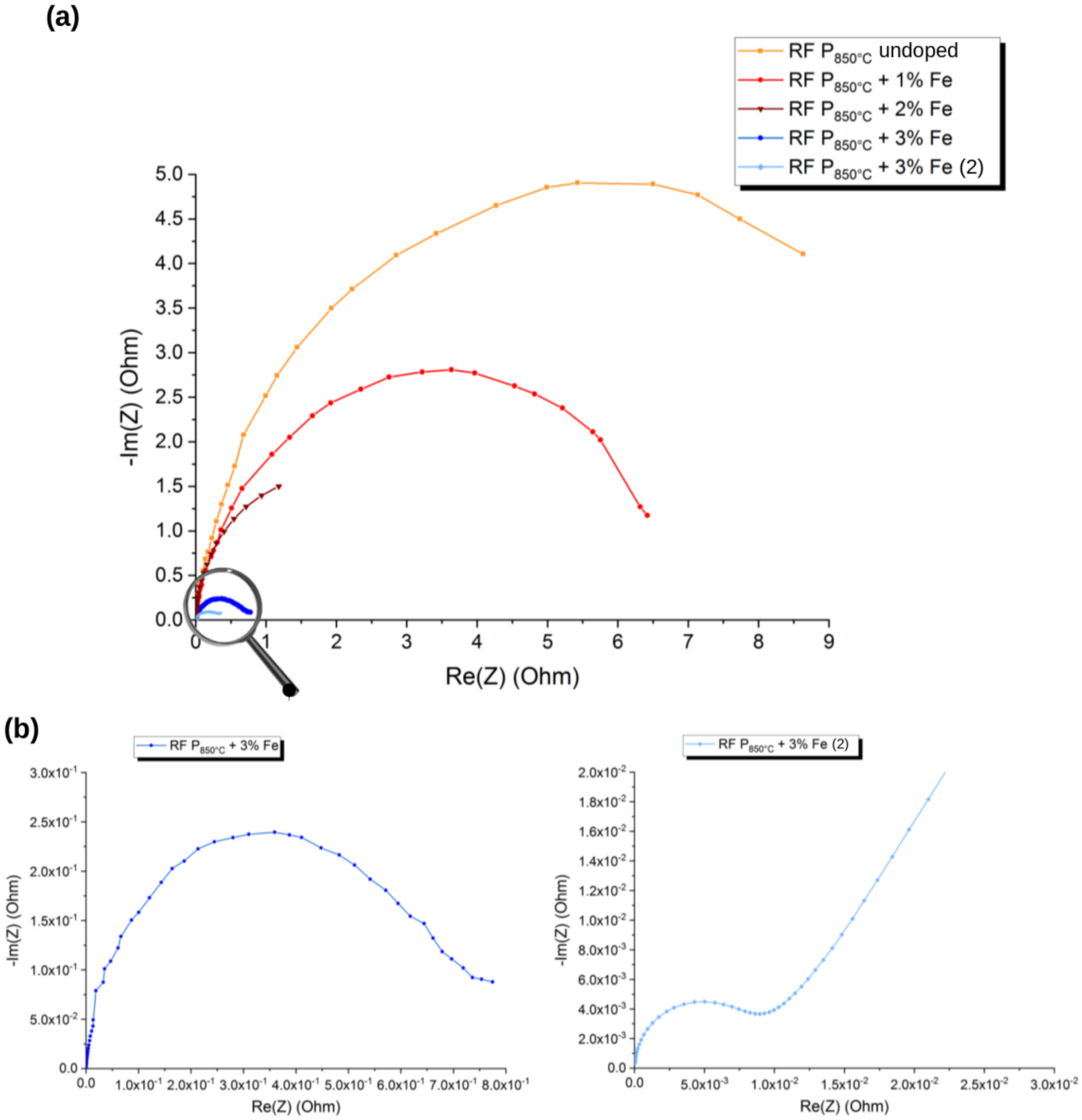

**Figure 4.** (a) Nyquist diagrams of the undoped RF xerogel pyrolysed at 850 °C and of RF xerogels pyrolysed at 850 °C and doped with 1–3 wt% Fe; (b) enlarged Nyquist diagrams of two areas of the xerogel doped with 3 wt% Fe, labelled ‘3% Fe’ and ‘3% Fe (2)’.

**Table 5.** Thermoelectric properties of the RF xerogels pyrolysed at 850 °C, with an iron doping level of 0–3 wt%.

| Sample | $\lambda$ (mW $m^{-1}$ $K^{-1}$) | $\sigma$ (S $m^{-1}$) | $\alpha$ (µV $K^{-1}$) | $ZT$ (300 K) | $\rho$ (kg $m^{-3}$) |
|---|---|---|---|---|---|
| RF P850 | 30 | 10 | 17 | $2.9 \times 10^{-5}$ | 85 |
| RF P850 + 1 wt% Fe | 30 | 12 | 18 | $3.9 \times 10^{-5}$ | 87 |
| RF P850 + 2 wt% Fe | 32 | 15 | 20 | $5.6 \times 10^{-5}$ | 89 |
| RF P850 + 3 wt% Fe | 34 | 10–30 | 18 | $2.9 \times 10^{-5}$ – $8.6 \times 10^{-5}$ | 92 |

To better understand the difference in electrical conductivity observed within the same material (Fig. 4b), the xerogel pyrolysed at 850 °C and doped with 3 wt% Fe was analysed by SEM coupled with EDX (Fig. 5). Although local, this analysis provides complementary information on the quality of the dispersion, and it seems to confirm the previous results, suggesting a non-uniform dispersion of the fillers in the material. Images A1, A1 (zoom) and A2 show an area of homogeneous dispersion, which EDX confirms to be doped with iron, the spectrum of A1 (zoom) showing a high-intensity Fe peak. By contrast, images B1, B2 and B3, taken in another area of the same material, are characteristic of a heterogeneous doping: the gel matrix is clearly separated from the dopant phase by a boundary, and image B3 even shows an agglomerate larger than 100 µm, which also explains the poor dispersion of iron in the pores of the gel, whose size is a few micrometers. Following these results, the conductive filler was changed in favor of rGO, in the hope of obtaining a more homogeneous dispersion with a relatively high doping level.

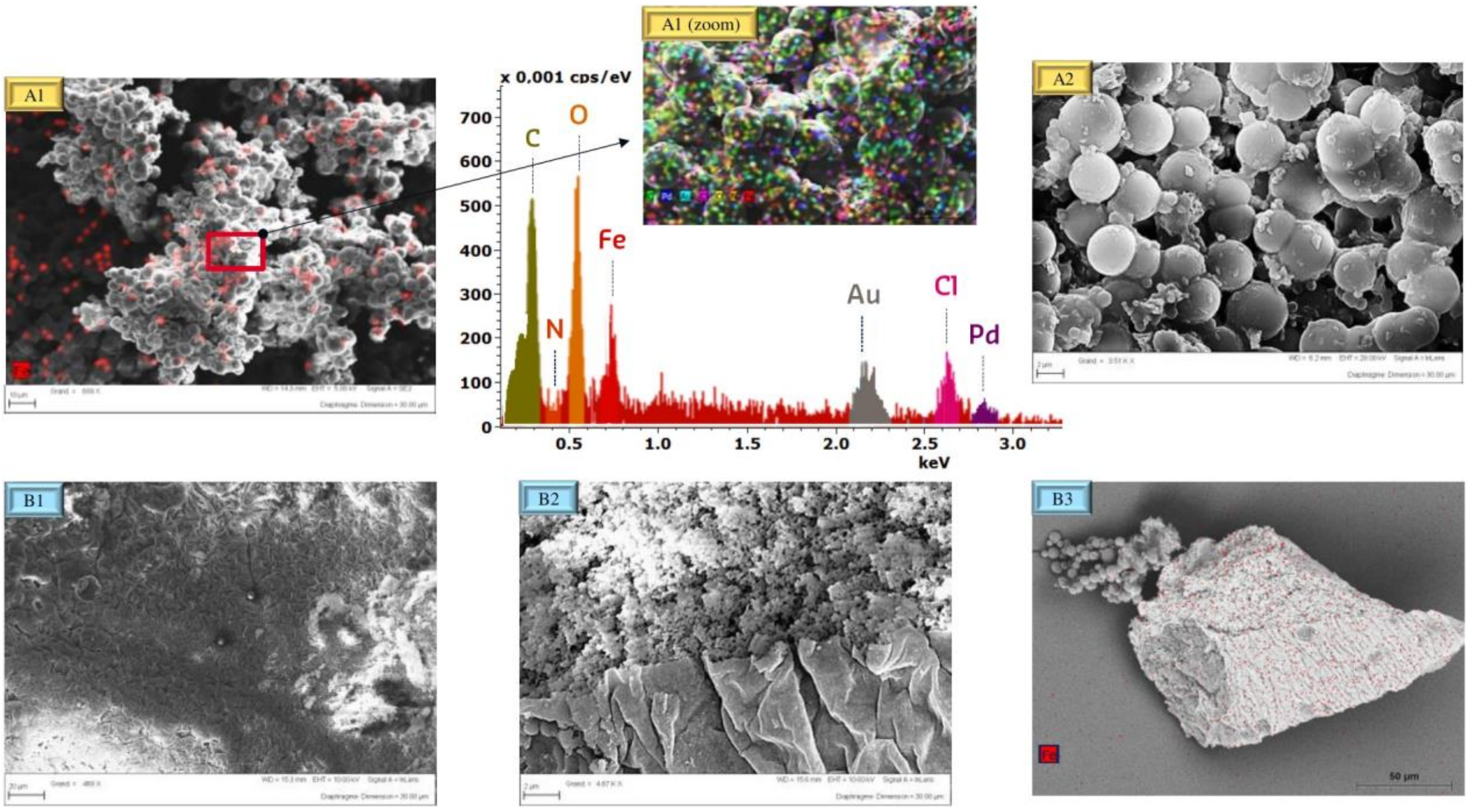

**Figure 5.** SEM/EDX images of RF P850 + 3 wt% Fe illustrating two heterogeneous areas: images A1 and A2 show an area of rather homogeneous filler dispersion, whereas images B1, B2 and B3 show an area of separation between the RF matrix of the gel and the dopant phase. The Au and Pd peaks of the EDX spectrum come from the conductive coating.

## 3.4 Doping with reduced graphene oxide

Fillers of high form factor have a width much smaller than their length. Among them, carbon fibers and nanofibers can form a conduction path at very low doping levels, their electrical conductivity being generally of the same order as that of graphite, $\sigma \approx 10^4$ S $m^{-1}$. Carbon nanotubes and rGO also have a high form factor and a high electrical conductivity, between $10^5$ and $10^7$ S $m^{-1}$, together with a high electronic mobility, and arrange quite easily in the three-dimensional networks of organic gels [43–46]. rGO is obtained by reducing graphene oxide (GO), itself produced by the oxidation and exfoliation of graphite. GO reduced during pyrolysis has already been combined with RF gels [14, 44], but, to our knowledge, only ref. [14] reported the TE properties of such materials, on freeze-dried samples. Unlike the difficulties encountered with the metal salts, materials with high rGO contents and a good mechanical strength were obtained. This is explained by the fact that rGO assembles easily with the microstructure of the gel to form sheets closely bound to the gel network, giving a three-dimensional connected network. Moreover, during pyrolysis, these sheets become conducting junctions as their residual oxygen groups are removed which facilitates the mobility of the charge carriers. A larger shrinkage than with metal salts is also observed with rGO . This results notably from the decrease in pore size during pyrolysis caused by the increasing number of interfaces between the rGO junctions and the gel network, which leads to a more compact structure [47]. Materials pyrolysed at 850 °C and 1050 °C with good mechanical properties could thus be produced, and the plates darken as the rGO content increases (Fig. 6).

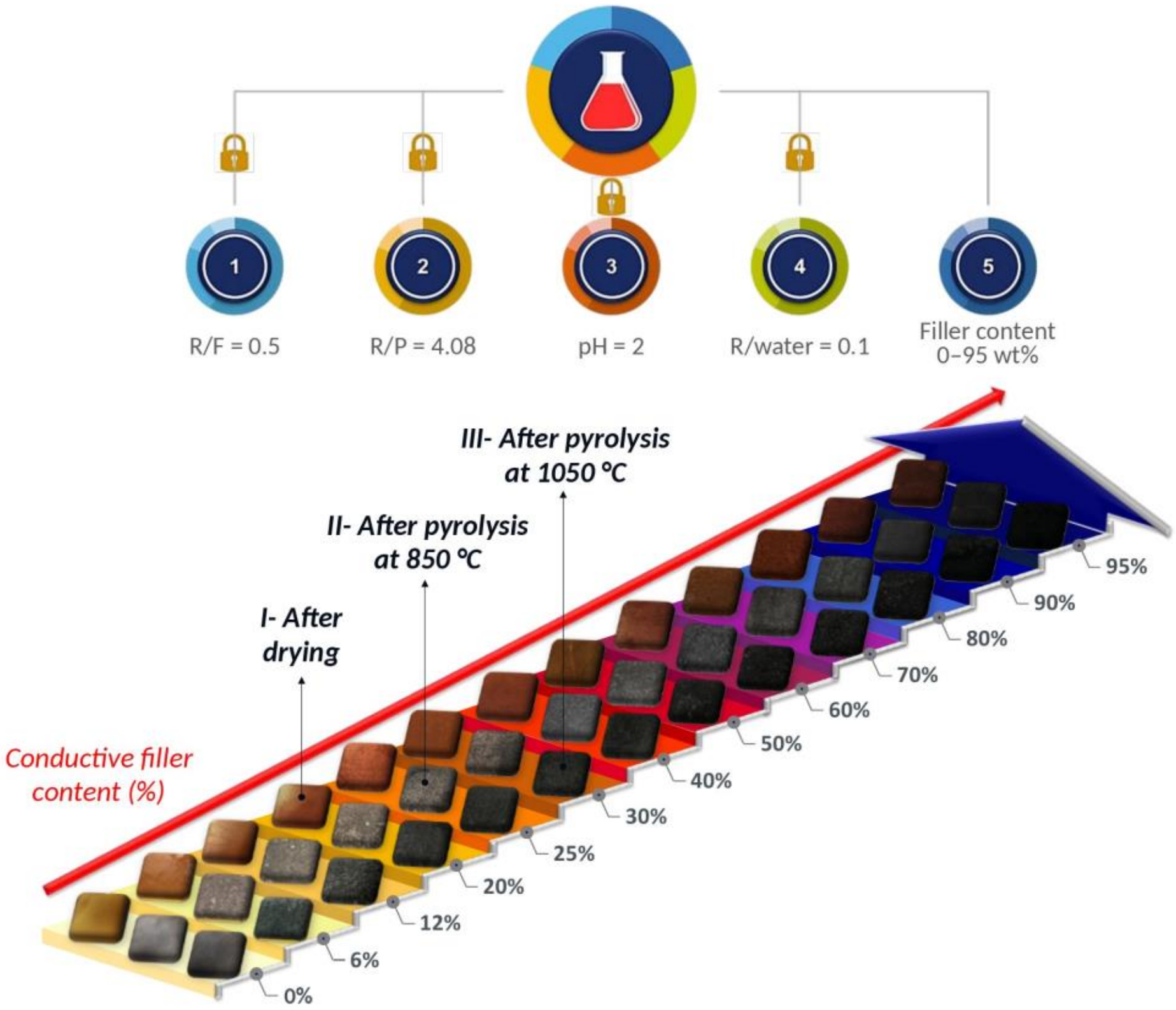

**Figure 6.** Synthesis parameters and photographs of the rGO-doped xerogels after drying, after pyrolysis at 850 °C and after pyrolysis at 1050 °C, for rGO contents from 0 to 95 wt%.

As for the metal salts, the dispersion of rGO in the RF matrix was checked by SEM (Fig. 7), which shows the evolution of the microstructure with the rGO content. For low doping levels (< 25 wt%), the graphene sheets are hardly present in the gel matrix, whereas the conductive rGO fillers are clearly present at higher doping levels. Between 40 and 70 wt%, the sheets are closely bound to the gel network, leading to a three-dimensional system in which rGO is completely mixed with the gel matrix. For too high doping levels (> 70 wt%), the excess of graphene gradually leads to a loss of cohesion between the gel matrix and rGO: the rGO particles tend to aggregate with each other to form large sheets without real interaction with the RF matrix, which would also explain the microcracks observed on the plates doped with 80 and 95 wt%. These images suggest that the percolation threshold is reached for doping levels between 40 and 70 wt%.

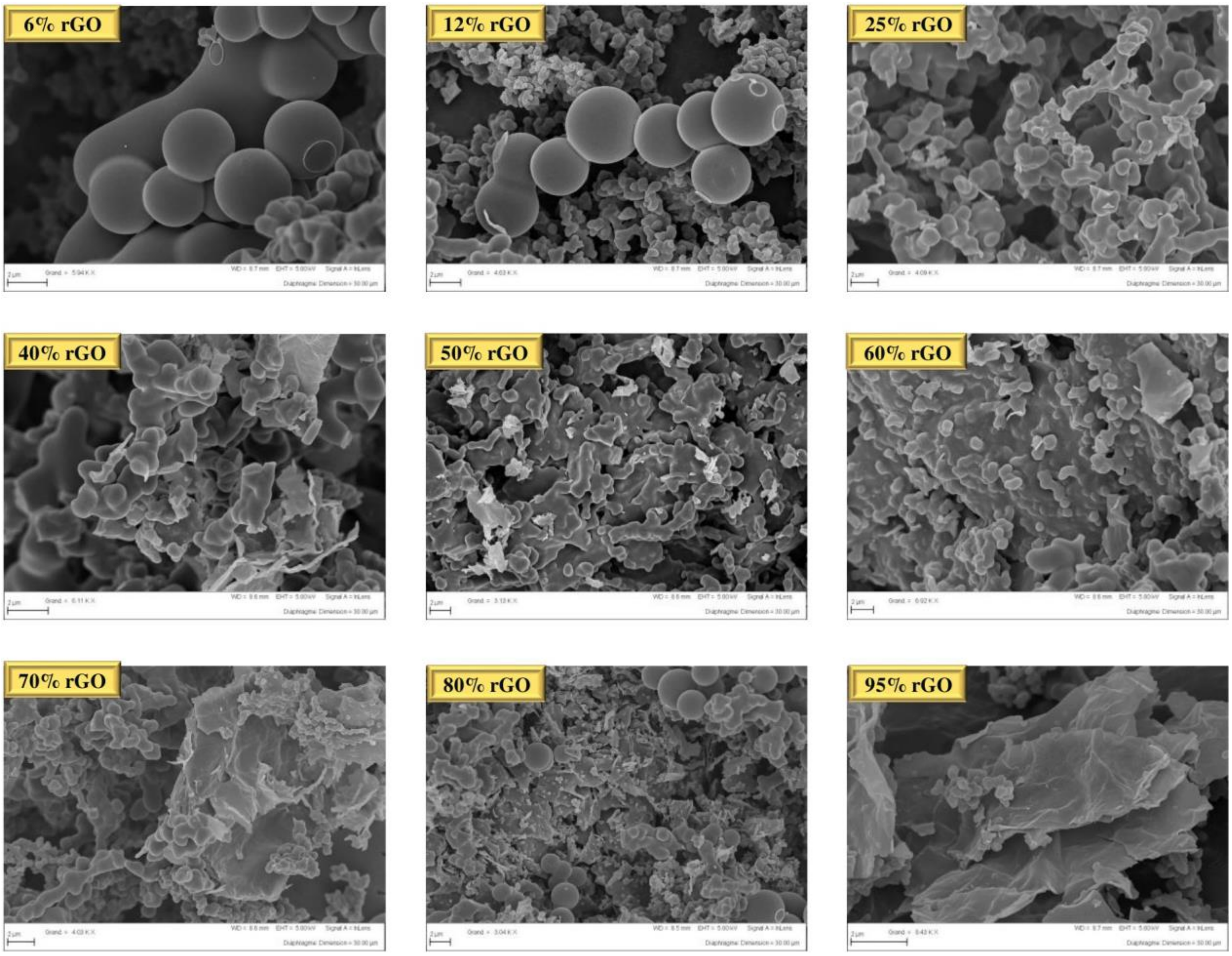

**Figure 7.** SEM images of RF xerogels pyrolysed at 1050 °C and doped with 6–95 wt% rGO.

To confirm this hypothesis, the electrical conductivity was measured to identify the optimal doping level for reaching the percolation threshold, together with the thermal conductivity, the Seebeck coefficient and the density (Table 6, Fig. 8). These results highlight three effects on the TE properties: those of the pyrolysis temperature, of the doping level and of the structural properties. As for the undoped xerogel (Section 3.2), increasing the pyrolysis temperature leads to a stronger microstructuring and a slight densification of the material, which favor the mobility of the charge carriers and thus improve the TE properties.

**Table 6.** Thermoelectric properties of the RF xerogels pyrolysed at 850 °C and 1050 °C, with an rGO doping level of 0–95 wt%.

| rGO (wt%) | Pyrolysis (°C) | $\lambda$ (mW $m^{-1}$ $K^{-1}$) | $\sigma$ (S $m^{-1}$) | $\alpha$ (µV $K^{-1}$) | $ZT$ (300 K) | $\rho$ (kg $m^{-3}$) |
|---|---|---|---|---|---|---|
| 0 | 850 | 30 | 10 | 17 | $2.9 \times 10^{-5}$ | 85 |
| 0 | 1050 | 32 | 67 | 15 | $1.4 \times 10^{-4}$ | 87 |
| 6 | 850 | 33 | 11 | 20 | $4.0 \times 10^{-5}$ | 87 |
| 6 | 1050 | 34 | 73 | 19 | $2.3 \times 10^{-4}$ | 88 |
| 12 | 850 | 35 | 12 | 25 | $6.4 \times 10^{-5}$ | 91 |
| 12 | 1050 | 37 | 82 | 23 | $3.5 \times 10^{-4}$ | 94 |
| 20 | 850 | 37 | 15 | 31 | $1.1 \times 10^{-4}$ | 96 |
| 20 | 1050 | 38 | 96 | 28 | $5.9 \times 10^{-4}$ | 98 |
| 25 | 850 | 38 | 17 | 35 | $1.6 \times 10^{-4}$ | 99 |
| 25 | 1050 | 40 | 107 | 34 | $9.3 \times 10^{-4}$ | 100 |
| 30 | 850 | 38 | 21 | 38 | $2.4 \times 10^{-4}$ | 103 |
| 30 | 1050 | 41 | 120 | 36 | $1.1 \times 10^{-3}$ | 105 |
| 40 | 850 | 39 | 30 | 40 | $3.7 \times 10^{-4}$ | 108 |
| 40 | 1050 | 42 | 146 | 39 | $1.6 \times 10^{-3}$ | 111 |
| 50 | 850 | 39 | 38 | 43 | $5.4 \times 10^{-4}$ | 112 |
| 50 | 1050 | 42 | 164 | 42 | $2.1 \times 10^{-3}$ | 114 |
| 60 | 850 | 40 | 43 | 45 | $6.5 \times 10^{-4}$ | 115 |
| 60 | 1050 | 43 | 175 | 44 | $2.4 \times 10^{-3}$ | 118 |
| 70 | 850 | 40 | 39 | 46 | $6.2 \times 10^{-4}$ | 117 |
| 70 | 1050 | 45 | 170 | 44 | $2.2 \times 10^{-3}$ | 118 |
| 80 | 850 | 41 | 31 | 43 | $4.2 \times 10^{-4}$ | 118 |
| 80 | 1050 | 45 | 159 | 40 | $1.7 \times 10^{-3}$ | 120 |
| 90 | 850 | 42 | 29 | 39 | $3.2 \times 10^{-4}$ | 120 |
| 90 | 1050 | 46 | 154 | 37 | $1.4 \times 10^{-3}$ | 122 |
| 95 | 850 | 43 | 27 | 36 | $2.4 \times 10^{-4}$ | 121 |
| 95 | 1050 | 47 | 152 | 34 | $1.1 \times 10^{-3}$ | 123 |

The doping level affects the properties of the material at several levels. First, the thermal conductivity increases with the doping level, from $\lambda \approx 30$ mW m$^{-1}$ K$^{-1}$ for the undoped material to $\lambda \approx 40$ mW m$^{-1}$ K$^{-1}$ at 50 wt% rGO and $\lambda \approx 45$ mW m$^{-1}$ K$^{-1}$ at 95 wt%. This can be explained by the very high thermal conductivity of graphene, $\lambda \approx 5000$ Wm$^{-1}$K$^{-1}$ [48], and by the densification due to the doping: as shown by the SEM images (Fig. 7), the graphene sheets are closely bound to the gel network, which decreases the pore volume and increases the density with the doping level, from $\rho = 87$ kg m$^{-3}$ for the pure material to $\rho \approx 110$ kg m$^{-3}$ at 50 wt% and $\rho \approx 120$ kg m$^{-3}$ at 95 wt%. All these values nevertheless remain acceptable, since the thermal conductivity remains very low, $\lambda \leq 47$ mW m$^{-1}$ K$^{-1}$, as does the bulk density, $\rho \leq 123$ kg m$^{-3}$.

The electrical conductivity and the Seebeck coefficient both clearly improve with the doping level. The electrical conductivity is multiplied by about 4 for the material pyrolysed at 850 °C, from 10 S m$^{-1}$ for the pure material to 43 S m$^{-1}$ at 60 wt% rGO, and by about 2.6 for the material pyrolysed at 1050 °C, from 67 to 175 S m$^{-1}$ at 60 wt% rGO; both maxima are reached at 60 wt%, before the conductivity decreases again. The Seebeck coefficient follows the same trend, with a threefold increase for both pyrolysis temperatures, from $\alpha \approx 15$ µV K$^{-1}$ for the pure materials to $\alpha \approx 45$ µV K$^{-1}$ at 60–70 wt% rGO. This improvement arises because, after pyrolysis, the graphene sheets combine with the RF matrix to form a three-dimensional network (Fig. 7) containing inter-aggregate junctions, which favors the transport of electrons and thus improves the electrical conductivity [44]. This is observed up to about 70 wt%, i.e., up to the percolation threshold. The Seebeck coefficient, however, generally decreases as the charge-carrier concentration increases [49], so the simultaneous increase in $\sigma$ and $\alpha$ is not straightforward to explain, although it has already been encountered in previous works [10–14]. In RF-derived hybrid aerogels containing carbon nanotubes, graphene or silver, it was attributed to energy filtering by potential barriers at the interfaces between the filler and the pyrolysed carbon [10, 12, 14], an explanation we also proposed for our fibre-doped carbogels [8]. It applies here with the same work-function difference as for the graphene/RF aerogels of ref. [14]: the work function of rGO ($\approx$ 4.2 eV [51]) is smaller than that of the pyrolysed carbon, estimated from that of graphite ($\approx$ 4.6 eV [50]), so the charge carriers cannot move easily between the rGO sheets and the pyrolysed RF matrix. Our results show that this effect is not specific to freeze-dried aerogels: it also occurs in xerogels dried by simple evaporation. Only the carriers with an energy higher than the barrier can move, whereas those of lower energy are scattered, which decreases the mean charge-carrier density and increases the Seebeck coefficient [52–58]. The simultaneous increase in $\alpha$ and $\sigma$ is also characteristic of electronic transport by tunnelling or electron hopping [59], suggesting the presence of a percolation threshold. For too high doping levels (> 70 wt%), by contrast, the percolation threshold is exceeded, and the potential barrier is markedly weakened by the excessive charge-carrier concentration. This explains the decrease of both the electrical conductivity and the Seebeck coefficient [10, 12]. It agrees with the SEM images and results from the difficulty of dispersing the rGO sheets completely and homogeneously in the initial gelation solution: the rGO layers aggregate, leading to a heterogeneous network structure that slows down the electron transport.

These mechanisms are illustrated in Fig. 8. In the classical description of electrical percolation [60, 61], already applied to these materials in ref. [8], the conductivity of a matrix loaded with conductive fillers shows three zones as the filler content increases: isolated fillers, a sharp increase around a critical content as conduction paths form, and a conducting plateau. The evolution of $\sigma$ with the rGO content (Fig. 8A) shows a percolation threshold resembling this – description, with zone I corresponding to the increase in the charge-carrier concentration, zone II to the percolation threshold, at which the material has its best TE properties, and zone III to the aggregation of the graphene sheets due to their poor dispersion at too high filler contents, which lowers the TE properties.

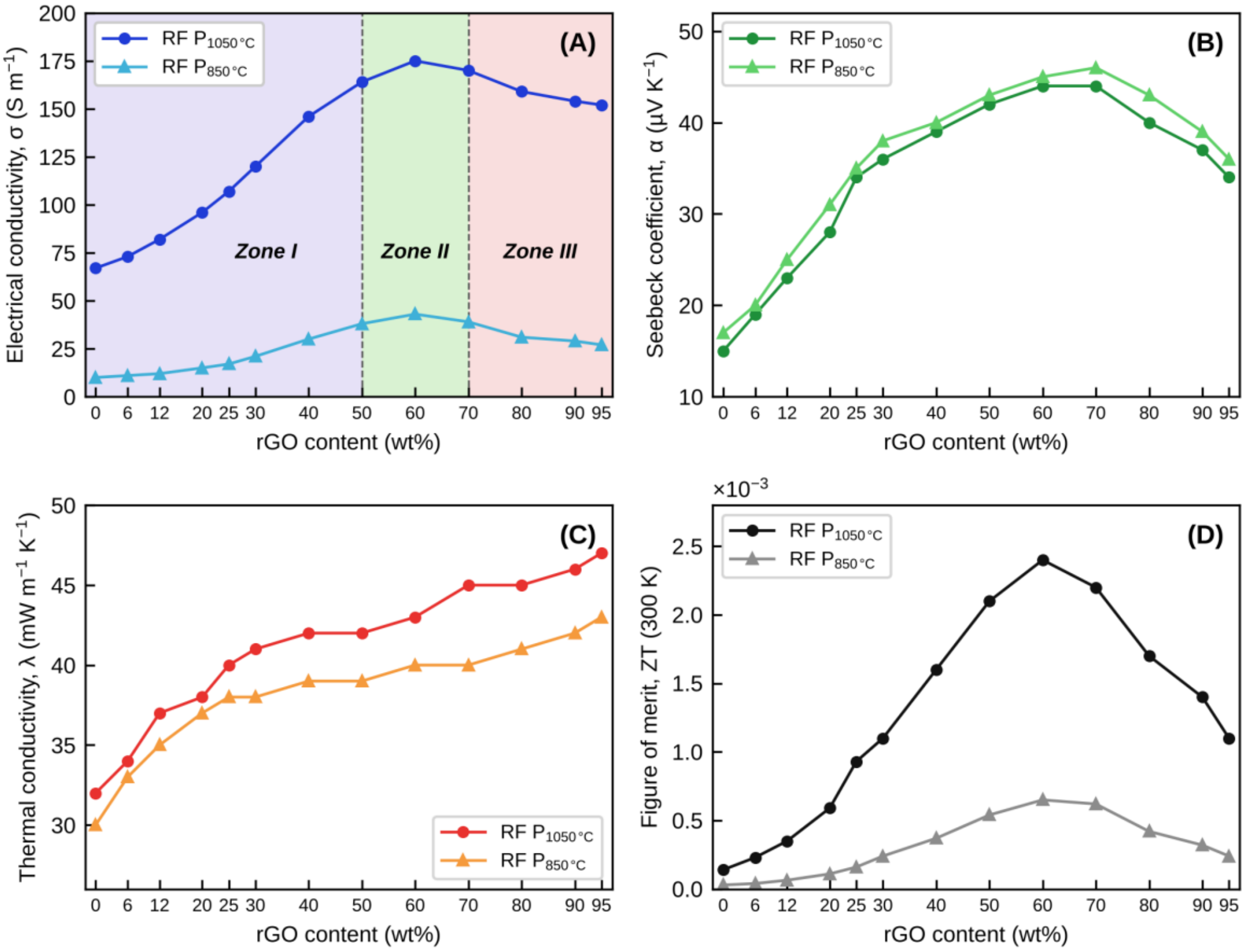

**Figure 8.** Thermoelectric properties of the RF xerogels pyrolysed at 850 °C and 1050 °C as a function of the rGO content (data of Table 6): (A) electrical conductivity, with the three zones discussed in the text, (B) Seebeck coefficient, (C) thermal conductivity and (D) figure of merit.

Finally, the xerogel doped with 60 wt% rGO can be compared with organic TE aerogels from the literature [10–14] (Fig. 9). Its figure of merit, $ZT(300\ K) = 2.4 \times 10^{-3}$, is close to that of the MWCNT/RF hybrid aerogel ($3.3 \times 10^{-3}$ at 58.5 wt% MWCNTs [10]) and about a quarter of those of the graphene/RF ($1.0 \times 10^{-2}$ at 40 wt% graphene [14]) and CNT–Ag ($1.1 \times 10^{-2}$ at 43 wt% Ag [12]) aerogels, which owe their higher ZT to higher power factors. These three hybrids, however, were freeze-dried as small monoliths, and their thermal conductivities, 60–95 mW $m^{-1}$ $K^{-1}$ by the transient plane-source method [10, 12, 14], are well above that of our material, $\lambda = 43$ mW $m^{-1}$ $K^{-1}$, measured with a heat-flow meter on $15 \times 15 \times 1$ cm plates: at equal thickness, our material would let through about 30–55% less heat. This advantage stems mainly from the matrix, whose thermal conductivity is about a third of that of the freeze-dried carbon

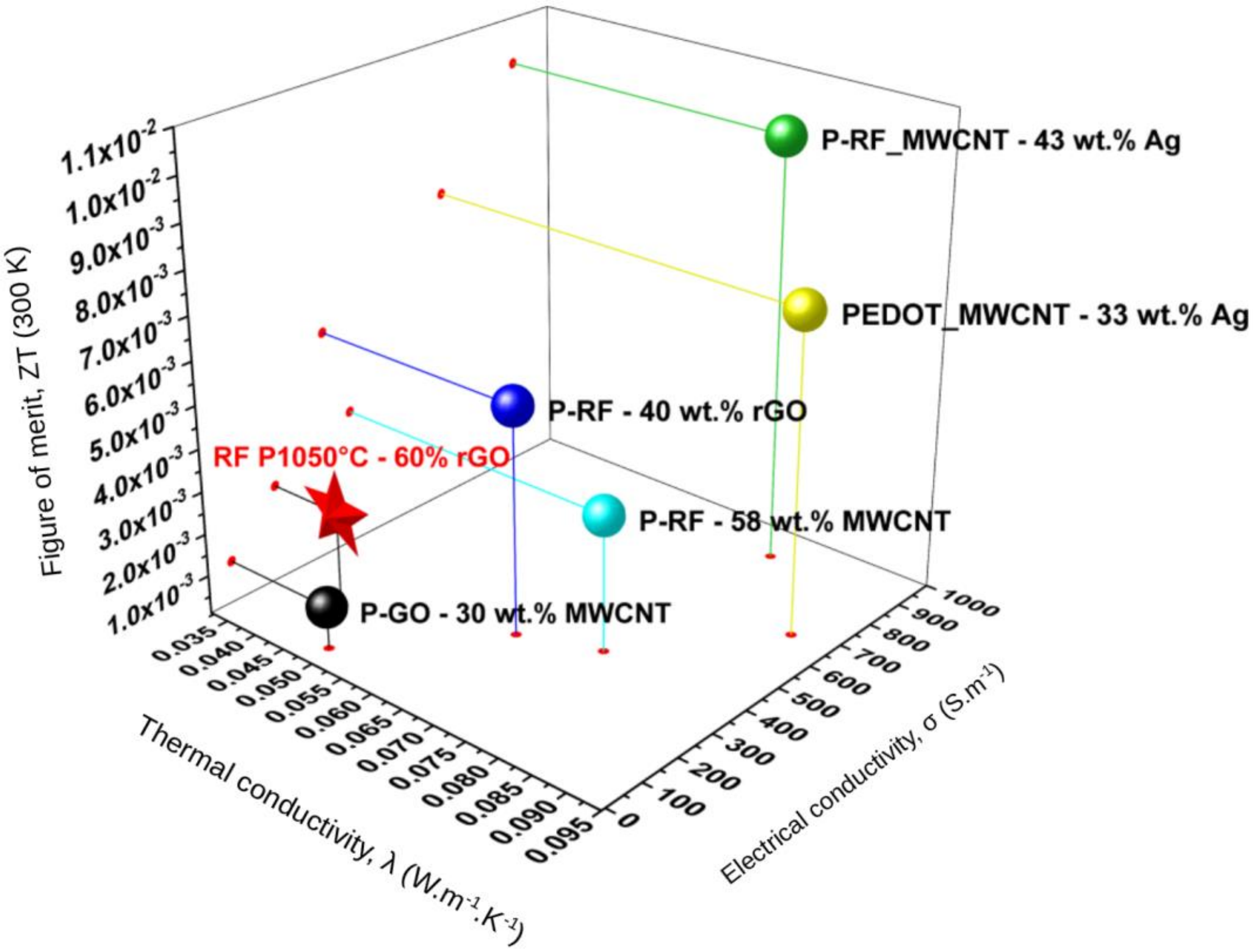

**Figure 9.** Comparison of the thermoelectric properties of doped aerogels from the literature [10–14] with the RF xerogel pyrolysed at 1050 °C and doped with 60 wt% rGO (red star).

RF aerogels of refs. [10, 14] (Section 3.2). RF P1050 + 60 wt% rGO is thus the material of Fig. 9 with the highest ZT for a thermal conductivity below 50 mW $m^{-1}$ $K^{-1}$. Its processing is also cheaper, since it avoids freeze-drying and directly gives large plates, but, like these hybrids, it relies on a costly filler: at such rGO contents, the material would be too expensive for thermal insulation over a large area with an insulation thickness of 1 cm.

Cheaper conductive fillers were therefore considered. Ground carbon fibers could not be dispersed homogeneously: they settled at the bottom of the mold, even with ultrasonication, and no xerogel plate could be obtained. Woven basalt and PANOX fibers, which hardly affect the synthesis chemistry and were impregnated by pouring the gelation solution onto them in the mold, gave the carbogels of ref. [8]. With 10 wt% PANOX fibers, the xerogel pyrolysed at only 850 °C reaches ZT(300 K) = $8.0 \times 10^{-4}$ with $\lambda$ = 37 mW $m^{-1}$ $K^{-1}$ and $\rho$ = 130 kg $m^{-3}$ [8]. This is a third of the ZT obtained with 60 wt% rGO, but with an inexpensive filler, which makes it the best cost/performance compromise for large-area applications.

## 4. Conclusions

We identified the synthesis parameters that allow pyrolysed RF xerogels to be produced at large scale by simple evaporative drying, with improved TE properties while remaining good thermal insulators, and studied the influence of the pyrolysis on their composition, porous texture and electrical conduction. Pyrolysis at 1050 °C increased the carbon content to 90 wt% and the BET surface area to about 820 $m^2$ $g^{-1}$, while the porosity remained above 85%, and gave a carbon xerogel with $ZT$ (300 K) = $1.4 \times 10^{-4}$. This value being low, the material was doped during gelation with metal salts and with rGO, and the influence of the doping level on its structure and TE properties was studied. The dispersion of the fillers in the RF matrix remains a delicate but crucial step to obtain a TE material with a good mechanical strength; ultrasonic mixing was used to improve it, and SEM allowed the quality of the dispersion to be evaluated and the structures of the different materials to be observed.

Copper acetate precipitated as $Cu(OH)_2$, and iron acetate could not be dispersed homogeneously above 3 wt%, so the percolation threshold was not reached. With rGO, an optimal doping level maximizes the figure of merit: with 60 wt% rGO, the xerogel pyrolysed at 1050 °C reaches $ZT$(300 K) = $2.4 \times 10^{-3}$, thirteen orders of magnitude higher than the non-pyrolysed material, with $\lambda$ = 43 mW $m^{-1}$ $K^{-1}$ and $\rho$ = 118 kg $m^{-3}$. This results from a simultaneous increase in the electrical conductivity and the Seebeck coefficient, attributed to a potential barrier at the rGO/carbon interfaces. This energy-filtering effect, previously reported for freeze-dried hybrid aerogels with thermal conductivities of 60–95 $mW\ m^{-1}\ K^{-1}$ [10, 12, 14], is thus obtained here in plates dried by simple evaporation, with a thermal conductivity about 30–55% lower. This difference comes mainly from the carbon matrix, whose thermal conductivity is about one third of that of the freeze-dried carbon RF aerogels used in these works. Such a doping level nevertheless implies a synthesis cost too high to be considered at the industrial scale, for which the PANOX fiber-doped xerogels of ref. [8] remain the best cost/performance compromise. Cheaper conductive fillers able to reproduce, at lower contents, the energy-filtering effect observed with rGO remain to be identified; the atomistic model of the RF network [9], together with machine-learning screening strategies [62], could help in this search.

## Acknowledgments

S.A. and J.G. acknowledge financial support from Hutchinson SA (Châlette-sur-Loing, France).

# Ambient-Dried Carbon Xerogels with Reduced Graphene Oxide for Thermoelectric Thermal Insulation

Shoeb ATHAR[1,2], Jérémy GUAZZAGALOPPA[1,2], and Philippe JUND[1,*]

1. ICGM, Univ Montpellier, CNRS, ENSCM, 34293 Montpellier, France
2. HUTCHINSON SA - Rue Gustave Nourry, 45120 Châlette-sur-Loing, France

[*] Corresponding author. E-mail address: philippe.jund@umontpellier.fr (Philippe JUND)

# Supplementary Information

## S1. Synthesis and doping

### S1.1 Pyrolysis programme

The dried xerogels were pyrolysed under a constant nitrogen flow of 25 mL $min^{-1}$ with the programme of Fig. S1: heating at 1 °C $min^{-1}$, a 1 h dwell at 140 °C to evaporate the water adsorbed at the surface, a 30 min dwell at the final temperature, 850 °C or 1050 °C, and cooling to room temperature under nitrogen. The final temperature, the heating rate, the dwell time and the inert-gas flow are the main parameters that control the structure of the carbon xerogel.

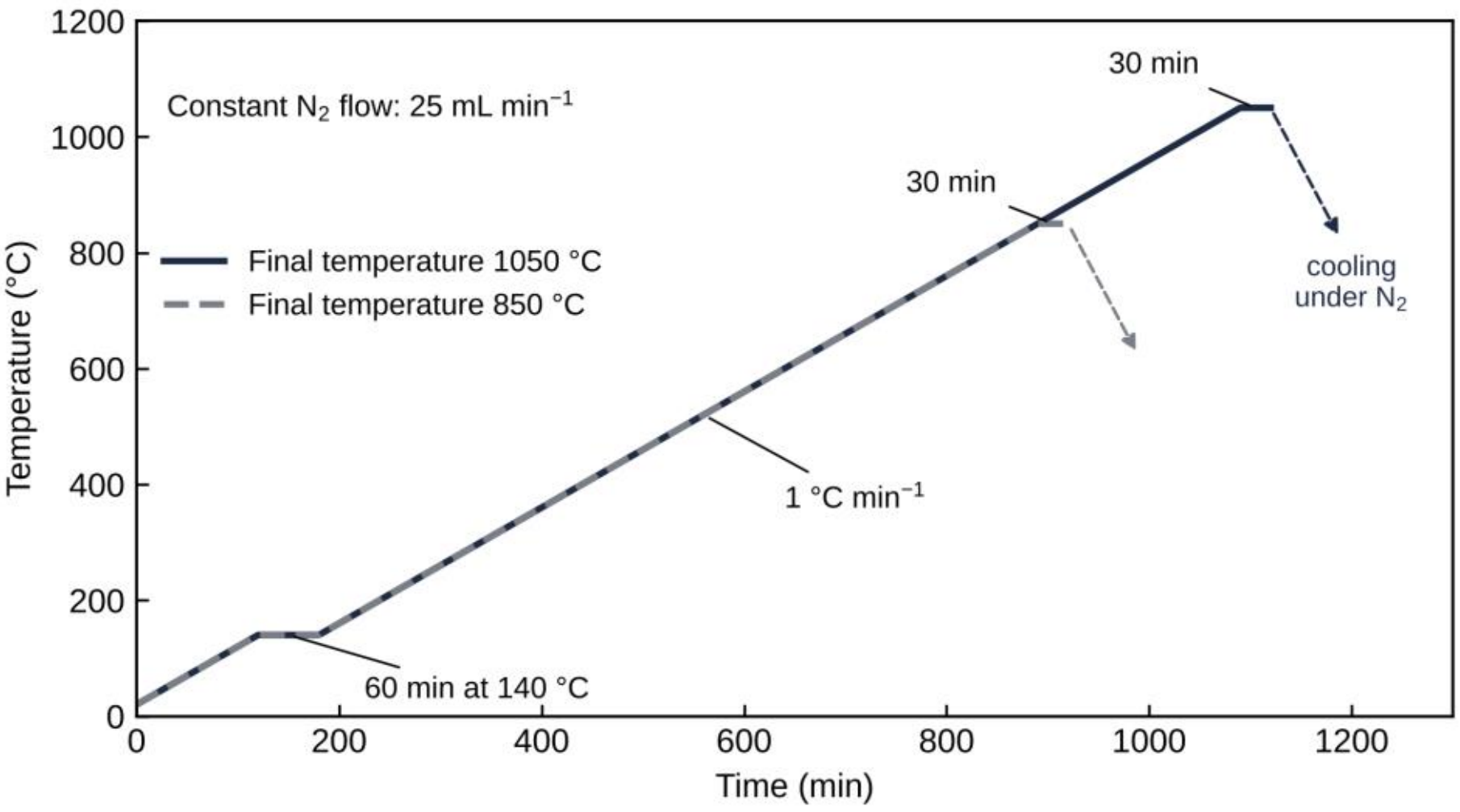

**Figure S1.** Temperature program used for the pyrolysis of the RF xerogels, for final temperatures of 1050 °C (solid line) and 850 °C (dashed line): heating at 1 °C $min^{-1}$ under a constant nitrogen flow of 25 mL min$^{-1}$, 60 min dwell at 140 °C and 30 min dwell at the final temperature, followed by cooling to room temperature under nitrogen.

## S1.2 Conductive fillers

The form factor of a filler, $D_{max}/D_{min}$, is the ratio of its maximum to its minimum Féret diameter, the Féret diameter being the distance between two parallel tangents to the particle contour [S1]; it governs the quantity needed to form a conduction path through the material. Fillers of low form factor ($D_{max} \approx D_{min}$), such as carbon blacks, metal powders and metal salts, require high contents, whereas fillers of high form factor, such as fibers, carbon nanotubes and rGO sheets, can form a conduction path at much lower contents. The fillers tested in this work are listed in Table S1.

**Table S1.** Conductive fillers tested in this work. Contents are expressed as in the main text (Section 2.3).

| Filler | Form factor | Supplier | Insertion in the RF xerogel | Contents tested |
|---|---|---|---|---|
| Iron acetate (AcFe) | Low | Sigma-Aldrich | Dissolved in the gelation water | 1–6 wt% |
| Copper acetate (AcCu) | Low | Sigma-Aldrich | Dissolved in the gelation water | ≈ 1 wt%[a] |
| Reduced graphene oxide (rGO) | High | Sigma-Aldrich | Dispersed in water by ultrasonication, then added to the gelation solution | 0–95 wt% |
| Ground carbon fibres | High | – | Dispersed in the gelation solution | –[b] |
| Woven basalt fibres (480 g m$^{-2}$) | High | Ferlam | Impregnated by the gelation solution in the mould | 0–20 wt%[c] |
| Woven PANOX fibres (450 g m$^{-2}$) | High | SGL Carbon | Impregnated by the gelation solution in the mould | 0–20 wt%[c] |

[a] Precipitated as $Cu(OH)_2$; no monolithic plate was obtained. [b] The fibers settled at the bottom of the mold, even with ultrasonication; no plate was obtained. [c] Results published in ref.[S2].

## S1.3 Ultrasonic dispersion

The fillers were dispersed by ultrasonication with a UP200St processor (Hielscher; 200 W generator, 45 mm transducer, 7 mm sonotrode): during the slow addition of the metal salts to the gelation solution and, for rGO, directly in its aqueous dispersion, before this dispersion was added to the gelation solution. The alternating compression and rarefaction cycles created in the liquid generate bubbles whose violent collapse, called cavitation, produces intense local heating (≈ 5000 K), high pressures (≈ 1000 atm) and very fast liquid jets [S3]. The resulting collisions break the van der Waals interactions between particles, so that agglomerates are broken into aggregates and then into individually dispersed particles, which reduces the quantity of filler needed to reach given properties.

# S2. Characterization techniques

## S2.1 Thermal conductivity

The thermal conductivity was measured with an HFM 436 heat flow meter (NETZSCH), a steady-state method suited to flat, square insulating samples and compliant with ISO 8301 [S4, S5], covering 2 mW $m^{-1}$ $K^{-1}$ to 2 W $m^{-1}$ $K^{-1}$ with an error of ±0.3 mW $m^{-1}$ $K^{-1}$. The sample is placed between a hot plate at $T_1$ and a cold plate at $T_2$, which impose a uniform heat flux density $q$ (Fig. S2). The heat flux crosses in series the sample, of thermal resistance $R_{\mathrm{x}}$, and a heat-flux transducer of known thermal resistance $R_{\mathrm{f}}$, $T'$ being the temperature at their interface:

$$q = \frac{T_1 - T'}{R_{\mathrm{x}}} = \frac{T' - T_2}{R_{\mathrm{f}}} \tag{S1}$$

so that:

$$R_{\mathrm{x}} = R_{\mathrm{f}} \frac{T_1 - T'}{T' - T_2} \tag{S2}$$

$T'$ is measured with a thermopile, whose electromotive force $e$ is proportional to the heat flux density:

$$q = \frac{T' - T_2}{R_{\mathrm{f}}} = fe \tag{S3}$$

where $f$ is the calibration constant of the instrument (W $V^{-1}$ $m^{-2}$), determined with reference samples, so that:

$$R_{\mathrm{x}} = \frac{T_1 - T'}{fe} \tag{S4}$$

Since $R_{\mathrm{f}} \ll R_{\mathrm{x}}$, $T' \approx T_2$ and:

$$R_{\mathrm{x}} = \frac{T_1 - T_2}{fe} \tag{S5}$$

The thermal conductivity of a sample of thickness $d$ is then:

$$\lambda = \frac{d}{R_{\mathrm{x}}} = \frac{fed}{T_1 - T_2} \tag{S6}$$

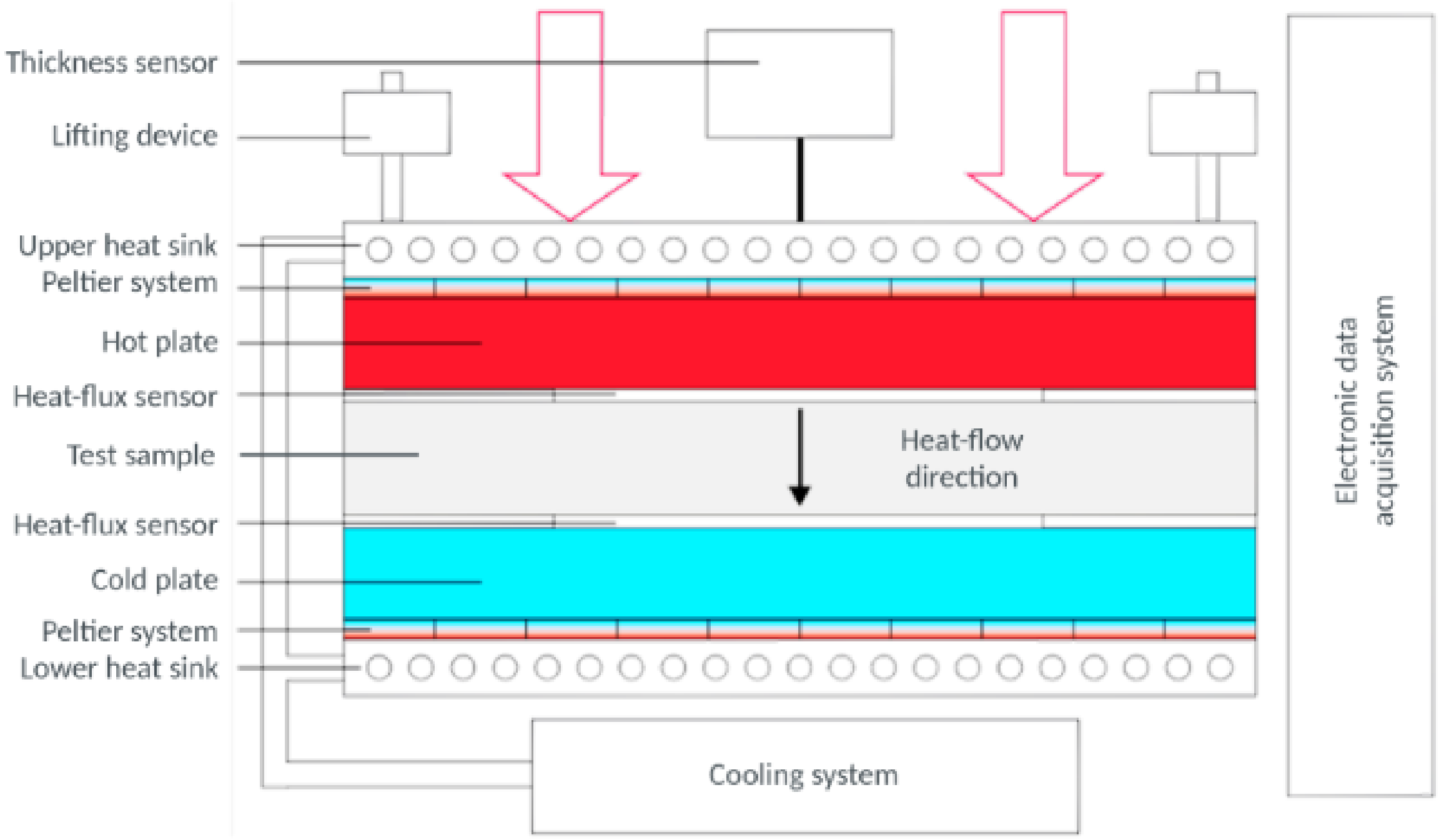

**Figure S2.** Design of the HFM 436 heat flow meter (NETZSCH): the test sample is placed between a hot plate and a cold plate, each regulated by a Peltier system and fitted with a heat-flux sensor (adapted from ref. [S5]).

## S2.2 Electrical conductivity

The electrical conductivity was measured by electrochemical impedance spectroscopy with an MTZ-35 impedance analyser (BioLogic) driven by the MT-Lab software [S6]. The sample was placed between two copper electrodes covering its two large faces, so that $\sigma$ was measured through the thickness of the plate, with graphene sheets on both faces to ensure a good electrical contact, and a sinusoidal voltage of 100 mV was applied from $10^{-1}$ to $10^{7}$ Hz; the system was checked beforehand to be linear, i.e. to obey Ohm’s law, which validates the contacts, and stationary. For an ideal resistor, Ohm’s law gives the resistance $R$ from the voltage $U$ and the current $I$:

$$R = \frac{U}{I} \tag{S7}$$

In an impedance measurement, a sinusoidal potential of amplitude $E_0$ and angular frequency $\omega$ is applied,

$$E(t) = E_0 \sin(\omega t) \tag{S8}$$

where $\omega$ is related to the frequency $\nu$ by:

$$\omega = 2\pi\nu \tag{S9}$$

and the response current, of amplitude $I_0$, is phase-shifted by $\varphi$:

$$I(t) = I_0 \sin(\omega t + \varphi) \tag{S10}$$

The impedance, of modulus $Z_0 = E_0/I_0$, is then:

$$Z = \frac{E(t)}{I(t)} = Z_0 \frac{\sin(\omega t)}{\sin(\omega t + \varphi)} \tag{S11}$$

and, with Euler’s relation,

$$e^{j\varphi} = \cos\varphi + j\sin\varphi \tag{S12}$$

it can be written in complex form:

$$Z(\omega) = \frac{E_0 e^{j\omega t}}{I_0 e^{j(\omega t + \varphi)}} = Z_0 e^{-j\varphi} = Z_0[\cos\varphi - j\sin\varphi] \tag{S13}$$

that is:

$$Z(\omega) = \mathrm{Re}(Z) + j\,\mathrm{Im}(Z) \tag{S14}$$

with:

$$\mathrm{Re}(Z) = Z_0\cos\varphi, \quad \mathrm{Im}(Z) = -Z_0\sin\varphi \tag{S15}$$

so that the modulus and the phase shift are:

$$Z_0 = \sqrt{\mathrm{Re}(Z)^2 + \mathrm{Im}(Z)^2}, \quad \varphi = \arctan\left(\frac{-\,\mathrm{Im}(Z)}{\mathrm{Re}(Z)}\right) \tag{S16}$$

The spectra were described by a parallel RC equivalent circuit, whose impedance is:

$$Z(\omega) = \frac{R}{1 + j\omega RC} \tag{S17}$$

In the Nyquist diagram, $-\mathrm{Im}(Z)$ as a function of $\mathrm{Re}(Z)$, this impedance is a semicircle of radius $R/2$, which tends to $R$ at low frequency and to zero at high frequency, with a maximum at $\omega = 1/(RC)$ (example in Fig. S3). The electrical conductivity of a sample of thickness $l$ and surface area $S$ is obtained from $R$:

$$\sigma = \frac{l}{RS} \tag{S18}$$

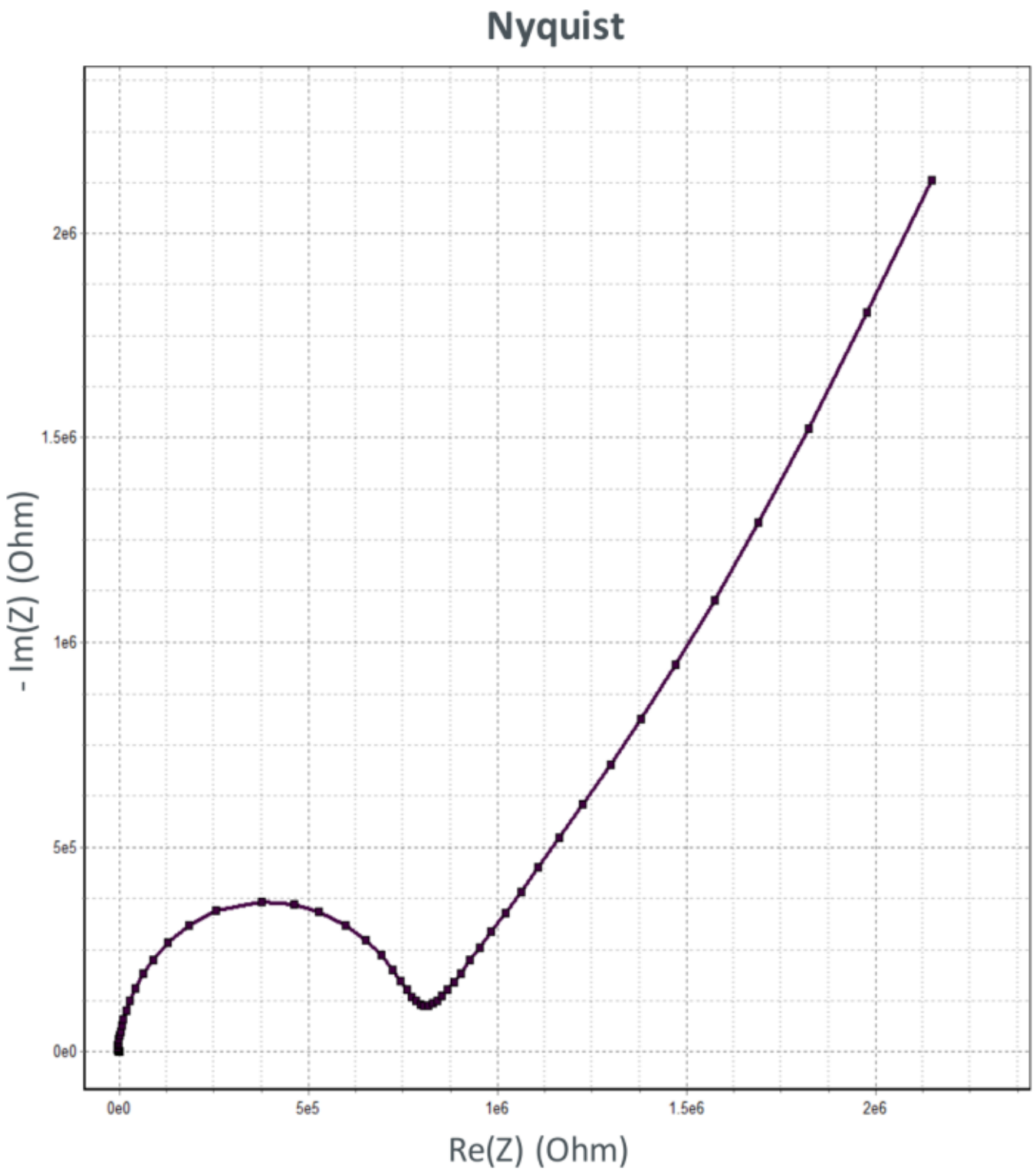

**Figure S3.** Example of a Nyquist diagram obtained with the MT-Lab software (BioLogic), from ref. [S7]; the semicircle at high frequency is that of the parallel RC circuit.

### S2.3 Seebeck coefficient

The Seebeck coefficient was measured under helium with a ZEM-3 system (Ulvac-Riko) [S8], on prismatic or cylindrical bars cut through the thickness of the plates, within the dimensions accepted by the instrument (2–4 mm thick or in diameter, 5–22 mm high), with flat end faces to ensure an ohmic contact with the electrodes. The sample is held vertically between the upper and lower blocks in the furnace (Fig. S4); the heater of the lower block creates a temperature difference along the sample, and the temperatures $T_1$ and $T_2$ and the voltage $\Delta V$ are measured by two thermocouples pressed against its side face, so that:

$$\alpha = \frac{-\Delta V}{T_2 - T_1} \tag{S19}$$

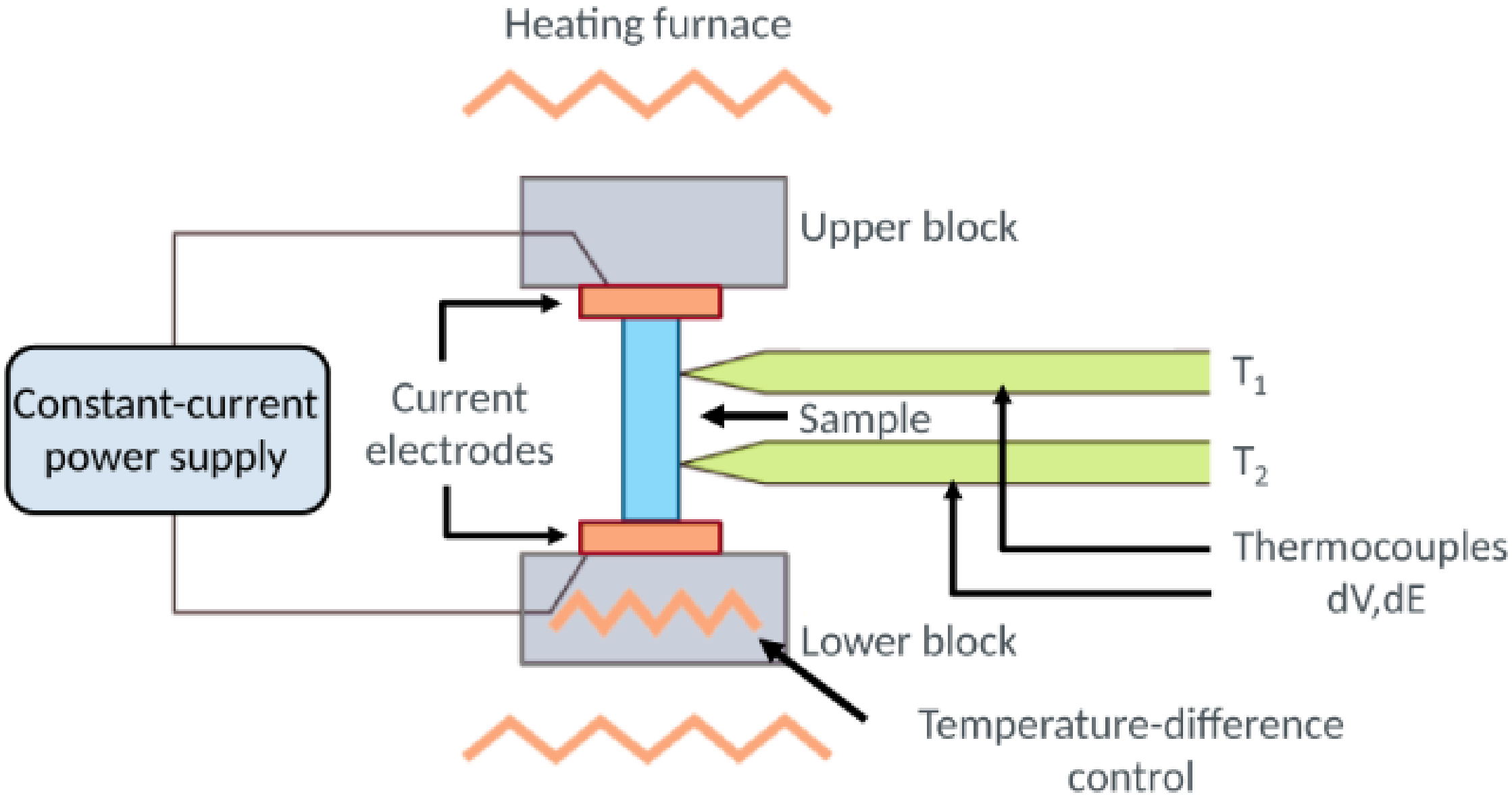

**Figure S4.** Principle of the ZEM-3 system (Ulvac-Riko): the sample is held vertically between the upper and lower blocks inside the heating furnace, and the heater in the lower block sets a temperature difference along it. Two thermocouples pressed against its side face measure $T_1$, $T_2$ and the thermoelectric voltage dE ($\Delta V$ in Eq. (S19)). For the four-probe resistance measurement, a constant current is applied through the current electrodes and the voltage drop dV is measured between the same thermocouple wires (adapted from ref. [S8]).

## S2.4 Scanning electron microscopy

SEM images were recorded with a Gemini 300 microscope (ZEISS) at 5 and 10 kV, after an Au/Pd coating, from the secondary and backscattered electrons emitted by the surface under the scanned electron beam, which give a topographic contrast and a chemical contrast that increases with the atomic number [S9]. Elemental maps were obtained by energy-dispersive X-ray (EDX) analysis with an XFlash 5030 detector (Bruker), from the X-ray photons whose energy is characteristic of each element.

## S2.5 Mercury porosimetry

Mercury porosimetry (AutoPore IV, Micromeritics; pore diameters from 3 nm to 1 mm) measures the volume of mercury, a non-wetting liquid, intruded into the pores of a dried sample as the pressure is increased stepwise; it gives the pore size distribution, the total pore volume, the bulk and skeletal densities and the porosity. Assuming cylindrical pores, the pore diameter $D$ is related to the pressure $P$ by the Washburn equation [S10]:

$$D = -\frac{4\gamma \cos\theta}{P} \tag{S20}$$

with $\gamma = 0.485$ N m$^{-1}$ the surface tension of mercury and $\theta = 130°$ its contact angle.

## S2.6 Nitrogen physisorption

Nitrogen adsorption–desorption isotherms were recorded at 77 K with a TriStar 3000 analyzer (Micromeritics), and the specific surface area was calculated by the Brunauer–Emmett–Teller (BET) method [S11], which extends the Langmuir monolayer model [S12] to multilayer physisorption:

$$\frac{\frac{P}{P_0}}{V\left(1-\frac{P}{P_0}\right)} = \frac{1}{CV_{\mathrm{m}}} + \frac{C-1}{CV_{\mathrm{m}}}\frac{P}{P_0} \tag{S21}$$

where $V$ is the quantity adsorbed at the relative pressure $P/P_0$ ($\mathrm{cm^3\ STP\ g^{-1}}$), $V_{\mathrm{m}}$ the monolayer capacity, and $C$ a constant related to the adsorption energy of the first layer, $E_1$, and to the liquefaction energy of the adsorbate, $E_{\mathrm{L}}$, $R$ being the gas constant and $T$ the temperature:

$$C = \exp\left(\frac{E_1 - E_{\mathrm{L}}}{RT}\right) \tag{S22}$$

$V_{\mathrm{m}}$ is obtained from the slope and intercept of Eq. (S21) in the range $0.05 < P/P_0 < 0.35$ [S13]. Assuming the packing of the condensed phase, the area occupied by one adsorbed molecule is [S14]:

$$\sigma_{\mathrm{m}} = 3.464\left(\frac{M}{4\sqrt{2}\rho N_{\mathrm{A}}}\right)^{2/3} \tag{S23}$$

where $M$ is the molar mass, $\rho$ the density of the condensed phase and $N_{\mathrm{A}}$ the Avogadro constant ($\sigma_{\mathrm{m}} = 0.162\ \mathrm{nm^2}$ for nitrogen), and the specific surface area is:

$$S_{\mathrm{BET}} = \frac{N_{\mathrm{A}}}{22414} V_{\mathrm{m}} \sigma_{\mathrm{m}} \tag{S24}$$

with $V_{\mathrm{m}}$ in $\mathrm{cm^3\ STP\ g^{-1}}$, $\sigma_{\mathrm{m}}$ in $\mathrm{m^2}$ and 22414 $\mathrm{cm^3\ STP\ mol^{-1}}$ the molar volume of an ideal gas.

## S2.7 Elemental analysis

The C, H, O and S contents were determined with a FlashSmart Elemental Analyzer 1112 (Thermo Fisher Scientific) [S15]. For C, H and S, the sample, weighed in a tin capsule, is burned by flash combustion in excess oxygen, and the gases released are carried by helium through a chromatographic column to a thermal conductivity detector (TCD) or, for sulfur, to a flame photometric detector. For O, the sample, weighed in a silver capsule, is pyrolysed in a chamber containing carbon and nickel, where its oxygen forms CO, which is separated and detected by the TCD.